\documentclass[twocolumn]{aastex7}

\usepackage{amsmath}
\usepackage{mathtools}
\usepackage{amsmath}
\usepackage[normalem]{ulem}
\usepackage{xspace}
\usepackage[
    dvipsnames,
    svgnames,
    x11names,
    table,
]{xcolor}

\newcommand{\carma}{CARMA\xspace}
\newcommand{\drw}{DRW\xspace}

\begin{document}

\title{Significance of periodicity in AGN light curves with the Karhunen-Loeve Expansion}

\author[0009-0009-0304-6753]{Alberto Diaz Hernandez}
\affiliation{Oregon State University \\
1500 SW Jefferson Way \\
Corvallis, OR 97331}
\email{blank}

\author[0000-0003-2742-3321]{Jeffrey S. Hazboun}
\affiliation{Oregon State University \\
1500 SW Jefferson Way \\
Corvallis, OR 97331}
\email{jeffrey.haboun@oregonstate.edu}

\author[0000-0003-1562-4679]{David Wright}
\affiliation{Oregon State University \\
1500 SW Jefferson Way \\
Corvallis, OR 97331}
\affiliation{Abdus Salam Centre for Theoretical Physics\\
Imperial College London\\
London SW7 2AZ, UK}
\email{blank}

\author[0009-0007-3309-6976]{Greta V.\ Varga}
\affiliation{Oregon State University \\
1500 SW Jefferson Way \\
Corvallis, OR 97331}
\email{vargagr@oregonstate.edu}

\begin{abstract}

Electromagnetic observations of active galactic nuclei (AGN) universally exhibit significant variability in their luminosity over time. This behavior is stochastic and believed to originate from dynamics within the accretion disk of the supermassive black hole (SMBH) at the heart of these galaxies. It is expected that within this population of AGN are supermassive black hole binaries (SMBHBs) which are predicted to drive a variety of periodic changes in luminosity. However, solitary AGN light curves are notorious for mimicking periodic behavior through intrinsic variability alone and are of serious concern to searches for SMBHBs. Gaussian process models used to characterize the intrinsic variability of AGN share this property. In this paper we present methods for analyzing time series realizations of a generic Gaussian process entirely in the frequency domain. We simulated realistic light curves of AGN with damped random walk (DRW) noise and used Bayesian inference to accurately recover DRW parameters. We highlight how the Karhunen-Loeve expansion can be used for a continuous autoregressive moving average (CARMA) model. Through this representation of the stochastic process we are able to calculate per-frequency false alarm probabilities for the presence of periodicity. The resulting Fourier coefficients and their covariance form a compact spectral data product for each AGN that can be reused to test any stationary noise model without returning to the light curve, and the false alarm probabilities are obtained in seconds rather than the minutes to hours required to simulate large ensembles of light curves.

\end{abstract}



\section{Introduction} 

The environment around an actively accreting supermassive black hole (SMBH) releases extraordinary amounts of energy, observable as luminous electromagnetic emission. While most galaxies house a SMBH at their cores, those in the process of feeding are called Active Galactic Nuclei (AGN) or quasars. Their emissions arise not from the black hole itself but from the hot accretion disk formed by in-falling material, whose structure has been studied for decades \citep{Shakura_1973}. Both general relativistic magneto-hydrodynamic (GRMHD) simulations and observations across all wavelengths suggest that the disk structure is inherently unstable, causing stochastic variability in the object's observed luminosity. The most common model used to characterize this behavior is the damped random walk (\drw) prescription \citep{Moreno_2019}.  This points to the stochastic behavior being governed by a first order, linear, stochastic differential equation (SDE). DRW is one of a general class of random processes, namely a subset of linear SDEs commonly called continuous auto-regressive moving average (\carma) processes. These were introduced as a model for AGN variability with \citet{Kelly_2009} and were physically motivated as being damped thermal fluctuations within an accretion disk driven by complex turbulent flows. Higher-order \carma models can describe AGN variability better than the DRW: the damped harmonic oscillator, a \carma(2, 1) process, better describes the light curves of both $\sim$12,700 SDSS Stripe 82 quasars and $\sim$21,800 quasars observed over 22 years \citep{2022ApJ...936..132Y,2025ApJ...992..130Y}. Whatever the model for the null hypothesis in periodicity searches, an incorrect noise model can bias the significance of candidate periodicities \citep{Sellam_2026}.

Adding another element to this already extreme environment are the most energetic gravitational events in the known universe: mergers of SMBHs. These are an inevitable consequence of galaxy mergers \citep{Haehnelt_2002}. The migration of both SMBHs to the center of the remnant galaxy is well understood. However, the precise dynamics of the supermassive black hole binary (SMBHB) after the orbital separation approaches a few parsecs is a subject of active research. The details of how binaries continue their descent past this region is the main contention of the notorious ``final parsec problem''. Based on hydrodynamic simulations\citep{2014ApJ...783..134F,2012ApJ...749..118S,2013MNRAS.436.2997D}, a consensus has begun to form on the structure of a SMBHB interacting with gas-rich environment. Both black holes retain their own small accretion disk (called mini-disks) and carve out a cavity within a much larger disk that encircles both \citep{Begelman_1980}. This is usually referred to as the circumbinary disk (CBD) and bears a visual resemblance to the eye of a tropical cyclone on earth. These simulations predict several phenomena which are directly observable as periodic changes in luminosity. In eccentric binaries the black holes are expected to peel off material from the inner edge of the cavity ``eye wall'' that periodically boost accretion \citep{Noble_2012}. Edge-on binaries (in particular those with small mass ratios) will experience relativistic Doppler boosting of their mini-disk emissions \citep{dOrazio_2015,2018MNRAS.476.4617C}. Large mass ratio binaries have a tendency to develop an over-density (commonly referred to as ``the lump'') near the CBD's inner edge that modulates mass flow into the ``eye'' \citep{2014ApJ...783..134F,2012ApJ...749..118S,2015ApJ...807..131S}. Binaries that directly eclipse each other will amplify each other's mini-disk emission through gravitational self-lensing flares \citep{Davelaar_2022}. Many binary candidates have been selected due to observed periodicity, through the robustness of using periodicity as a binary signature the subject of much discussion \citep{Graham_2015,Charisi_2015,dOrazio_2015,Foustoul_2025,Huijse_2026,ElBadry_2026}.

Central to this skepticism is the rather notorious tendency that solitary SMBHs have of producing quasi-periodic variability purely through the inherent variability of an accretion disk. This is a general issue with noise processes that have red spectra: realizations will often contain very convincing periodicities \citep{Vaughan_2016,ElBadry_2026}. This behavior will easily mimic the deterministic binary signatures that SMBHB searches are looking for \citep{Liu_2018}. If not careful, one could easily fall into the trap of prematurely declaring the detection of a periodic SMBHB signature when the observations cannot be statistically distinguished from noise.

Of particular interest is the difficulty in analyzing unevenly-sampled, gappy data for periodic signals. The periodogram is of limited use as it suffers from biases, spectral leakage, and does not become more accurate as more data is added \citep{Priestly_1981} \citep{Scargle_1982}. It is also insensitive to non-sinusoidal signals, such as those expected from binaries, even when red noise is accounted for \citep{Lin_2026}. Seasonal gaps remain a serious problem to a myriad of methods including the structure function approach\citep{Moreno_2019}, the weighted wavelet Z-transform \citep{Grant_1996}, and stochastic recurrent neural networks \citep{Sheng_2022}. Various prescriptions have been developed to deal with these issues \citep{Horne_1986,Vaughan_2010,Lefkir_2025}, but they do not apply in all circumstances. Fitting the data in the time domain bypasses these considerations by assuming the data is a realization of a Gaussian process (GP). This approach is very robust as the likelihood calculation will automatically take into account uneven sampling effects; however, this method normally scales poorly with the number of data points as the required matrix inversions scale on O(\(n^3\)) with the number of samples. \citet{Kelly_2014} showed that CARMA models have a state-space representation which scales at a much more favorable O(\(n\)). Recent tools extend fast time-domain CARMA modeling to multiband light curves from LSST \citep{2026ApJ...998..144Y}. Unfortunately, by taking the process into the time domain, the statistics of its spectrum become more difficult to interpret.

Consequently, a method is needed to rigorously quantify the probability that a GP will generate a sinusoidal signal with a specific amplitude, frequency, and phase. Only if we observe a periodicity which falls significantly outside the bounds of what we expect from the noise process can we be confident that this periodicity is a real signal.

This paper is organized as follows. In Section \ref{sec: methods}, we will outline the ``Bayesian Fourier series'' (BFS) method  as well as briefly describe what a CARMA process is and why they are of interest in AGN research. We also introduce the Karhunen-Loeve (KL) expansion as the spectral representation of a stochastic process. This novel method leverages the representation's nice statistical properties to obtain an exact probability distribution of Fourier coefficients. An example is included for a DRW process. Lastly, the exact Fourier-coefficient distribution from the KL expansion is built into an efficient Bayesian parameter estimation framework. In Section \ref{sec: sim}, we detail how realistic AGN light curve datasets were simulated to include observational effects and seasonal gaps. In Section \ref{sec: results}, our analysis method is evaluated for accuracy in its parameter recovery as well as the distribution over many realizations. The effect of seasonal observation gaps on the analysis is also assessed. 

\subsection{CARMA Models} \label{sec: carma}

A SDE is formally defined with the toolkit of stochastic calculus, the details of which are well beyond the scope of this paper \citep{Gard_1988}. However, in a qualitative sense they can be thought of as the result of taking a familiar, deterministic differential equation and driving it with random perturbations (according to some well defined noise process) \citep{Moreno_2019}. Results in this field of mathematics are used extensively in econometrics, biology, and chemistry. SDEs can take forms as diverse as their deterministic counterparts, but for our purposes we may restrict ourselves to linear, ordinary, stable SDEs. These are the \carma processes.

All \carma models can be classified by their order (p, q). The DRW process (also called the Ornstein-Uhlenbeck process) is a \carma(1, 0) process, and its corresponding SDE can be written as 
\begin{equation} \label{eq:1}
    \frac{d}{dt}x(t) + \frac{1}{\tau}x(t) = \sigma\sqrt{\frac{2}{\tau}}\,\epsilon(t),
\end{equation} 
The process is stationary with variance $\sigma^2$ and autocovariance $\sigma^2 e^{-|\Delta t|/\tau}$, so $\sigma$ is the rms amplitude of the process (in magnitudes) and $\tau$ its damping timescale. We refer to $\sigma$ as the amplitude throughout.
The solutions \(x(t)\) are continuous functions of time and depend both on the process parameters (\(\sigma , \ \tau\)) and \(\epsilon(t)\). The latter is a continuous-time white-noise random process with zero mean and unit spectral density. Oftentimes called Gaussian noise; this object is the source of stochasticity, as each random realization of \(\epsilon(t)\) will result in a different solution.

The SDE for a general \carma(p, q) process is 
\begin{align}
\begin{aligned}
    \alpha_{p}\frac{d^{p}}{dt^{p}}x(t)& + \alpha_{p-1}\frac{d^{p-1}}{dt^{p-1}}x(t)+ ... + \alpha_{0}x(t) =  \\& \beta_{q} \frac{d^{q}}{dt^{q}}\epsilon(t) + \beta_{q-1}\frac{d^{q-1}}{dt^{q-1}}\epsilon(t)+ ... + \beta_{0}\epsilon(t) ,
\end{aligned}
\end{align}
as seen in \citet{Kelly_2014}. The next simplest case, \carma(2, 1), is the damped harmonic oscillator (DHO), which has been fit to large quasar samples \citep{2022ApJ...936..132Y,2025ApJ...992..130Y}.

Upon inspection we see that p refers to the highest order derivative of \(x(t)\) in our equation. Were we to take only the left-hand side of this equation and set the right-hand side to zero, we would recover an ordinary (and deterministic) homogeneous linear differential equation. This is the auto-regressive (AR) portion of a \carma process and along with the set of coefficients {\(\alpha\)} (called the auto-regressive parameters), determine the system's response to external forcing. Of particular note is that due to the equation's linearity we can calculate its Green's function and inspect the impulse response. For the system to be stable we require that the response decays off over time, which restricts the allowed auto-regressive coefficients to those whose associated polynomial
\begin{align}
\begin{aligned}
    \sum_{i=0}^p\alpha_{i}z^i =  0,
\end{aligned}
\end{align}
have solutions with non-positive real parts.

Turning our attention to the right-hand side we see that q refers to the highest order derivative of \(\epsilon(t)\) in our equation. Of course the ``derivative'' operator in this case is acting on a random process, and is thus a creature of stochastic calculus. \footnote{The courageous reader is referred to \citet{agram2019} for details on the Hida calculus.} This is the moving-average (MA) portion of a \carma process and along with the set of coefficients {\(\beta\)} (called the moving-average parameters), determine the external forcing which is driving the system. 

These two aspects of the process compete with one another; the MA portion constantly jostling the system with a (continuous) train of impulses, and the AR portion attempting to dampen the system back to equilibrium. To prevent the MA portion from taking over and causing runaway behavior it is also required that p $>$ q. That is the AR portion must be of strictly higher order than the MA portion. This preserves stationarity, ensuring that the ensemble of realizations this process produces has some key statistical properties.
Firstly, it will have a time-invariant 1st moment. That is, the expectation value of the process' mean value must be a constant over time. Secondly the process' autocovariance function (sometimes called the covariance kernel) \(K(t, s)\) will be symmetric, time-shift invariant, and integrable.

The kernel function describes the correlation between two observation based on their temporal separation. For a \carma(p, q) process the kernel is a sum of exponential functions,
\begin{align}
    K(\Delta t) \!= \!\!\!\sum^p_{k=1}
    \frac{ \big[ \sum_{k=0}^{q} \beta_k(r_k)^l \big] \big[ \sum_{k=0}^{q} \beta_k(-r_k)^l \big]}
    { -2 \mathrm{Re}(r_k)\prod_{l=1, l \neq k}^{p} (r_l-r_k)(r_l^*+r_k)}e^{r_k \Delta t}.
\end{align}

All \carma models have a power spectral density (PSD) via the Wiener–Khinchin Theorem \citep{Priestly_1981}. Thanks to the restrictions outlined above the PSD, $P(\omega)$, will take the particularly nice form of a rational function of angular frequency,
\begin{align}
\begin{aligned}
    P(\omega) = \frac{{\lvert \sum_{k=0}^{q} \beta_k(i\omega)^k \rvert}^2}{{\lvert \sum_{j=0}^{p} \alpha_j(i\omega)^j \rvert}^2}.
\end{aligned}
\end{align}
However, if we compute the auto-correlations between observed values (or perform a discrete-time Fourier transform) of a particular realization, we will not generally recover the correlations specified by the covariance kernel (or the power predicted by the PSD at each frequency). These functions describe the statistics of the process as a whole, and they hold only for the ensemble of possible realizations.

This distinction matters most for the PSD, which we use throughout this work. For a \emph{deterministic} signal, the PSD gives the power at each frequency exactly. For a stochastic signal, the power at each frequency is instead drawn from a probability distribution. The PSD of a \carma process is the \emph{expectation value} of that power. An observed spectrum, like the realization itself, is a single random draw from the process ensemble. To characterize the frequency-domain statistics of a \carma model, we therefore need the full \textit{a priori} distribution of the spectrum.

\section{Methods} \label{sec: methods}

\subsection{Bayesian Fourier Series Analysis} \label{sec:bfs}

In this section we will detail the analysis method we will call a BFS.  Similar methods are used extensively in the pulsar-timing community as a model-agnostic way to characterize time-series data in the frequency domain. While the Bayesian formalism for a general linear model, including the orthogonalization of the basis functions used below, was first published in lecture notes by \citet{Bretthorst_1988}, \citet{Lentati_2013} applied it to pulsar timing arrays with Gaussian priors on the Fourier coefficients, marginalizing over them analytically. More recent pulsar-timing work instead samples the coefficients themselves, by Gibbs sampling \citep{Laal_2023,Laal_2025} or by Hamiltonian Monte Carlo after a whitening transformation \citep{Gundersen_2026}, and treats the coefficient posteriors as a data product in their own right. This section applies these techniques to AGN lightcurve data.

We first assert that our data {\(x_i\)} is made up of a model {\(f(t)\)} in addition to random noise,
\begin{equation} \label{eq:bfs-1}
    x_i = f(t_i) + \epsilon_i.
\end{equation} 
The data's deviation from the model is known as the residual {\(\epsilon_i\)}\,, and we attribute it to a random noise process which exists separately from our model.

The model is assumed to be descriptive enough as to absorb all the useful information present in the data. This corresponds to having residuals that do not contain much information. We can conclude that these residuals must then be drawn from a distribution which minimizes the amount of information learned from each random draw, given the noise level present in the data. 

We can solve this minimization problem explicitly \citep{Bretthorst_1988} to find this distribution is a Gaussian whose standard deviation \(\sigma\) is the RMS noise level. The likelihood of a residual, given a data point \(x_i\) and a model \(f(t_i)\), is then 
\begin{align}\label{eq:prob}
    P(\epsilon_i \mid \sigma)
    &=  \frac{1}{\sqrt{2\pi\sigma^2}} \exp{\left(-\frac{\epsilon_i^2}{2\sigma^2}\right)}.
\end{align} 
The set of data {\(\{x_i\}\)} is modeled as a linear combination of arbitrary basis functions \(M_j(t)\), each of which is multiplied by a coefficient \(\mathcal{B}_j\):
\begin{align}
    f(t)
    &= \sum_{j=1}^{m} \mathcal{B}_j M_j(t).
\end{align} 
These functions may be chosen according to whatever principled way the analyst wishes to characterize the data. The value of each coefficient will be later inferred from the data as probability distributions.

With the assertion that the residuals are exclusively due to Gaussian noise, we can insert the model and observed data into the likelihood. This argument is what lets us arrive naturally at a GP description of the data. Substituting Equation~\eqref{eq:bfs-1} into Equation~\eqref{eq:prob} gives
\begin{align}
    P(x_i \mid \vec{\mathcal{B}})
    &=  \frac{1}{\sqrt{2\pi\sigma^2}} \exp{\left(-\frac{\left[x_i - f(t_i)\right]^2}{2\sigma^2}\right)}.
\end{align} 
The squared term can be expanded to write the model {\(f(t)\)} explicitly in terms of its basis functions and coefficients,
\begin{align}
    \begin{aligned}
        \left[x_i - f(t_i)\right]^2 
        &=  x_i^2  - 2 x_i f(t_i) + f(t_i)^2,
        \\
        \\
        = x_i^2 - 2 \sum_{j=1}^{m}& x_i \mathcal{B}_j M_j(t_i) + \sum_{j=1}^{m}\sum_{k=1}^{m}\mathcal{B}_k \mathcal{B}_j M_k(t_i) M_j(t_i).
    \end{aligned}
\end{align}

Assuming that the residuals for each of the $n$ data points are statistically independent, the likelihood of each data point can be easily combined into a single likelihood:

\begin{align}
\begin{aligned}
    P(\vec{x} \mid \vec{\mathcal{B}}) 
    &=  \prod_{i=1}^n P(x_i \mid \vec{\mathcal{B}}),
    \\
    &= \left(2\pi\sigma^2\right)^{-n/2} \exp{\left(-\frac{1}{2\sigma^2}\sum_i^n\left[x_i - f(t_i)\right]^2\right)}.
\end{aligned}
\end{align}

Expanding the squared term in this likelihood yields the following:

\begin{align}
\begin{aligned}
    \sum_{i=1}^{n} \left[x_i - f(t_i)\right]^2 
    =& \sum_{i=1}^{n} \left[ x_i^2 - 2 \sum_{j=1}^{m} x_i \mathcal{B}_j M_j(t_i) \right],
    \\
    &+ \sum_{j=1}^{m}\sum_{k=1}^{m} g_{jk}\mathcal{B}_k \mathcal{B}_j.
\end{aligned}
\end{align}

With \(g_{jk}\) being the elements of an ($m\times m$) real symmetric matrix \(\mathbf{g}\),

\begin{align}
     \mathrm{g}_{jk} = \sum_{i=1}^{n} M_j(t_i) M_k(t_i).
\end{align}

The basis functions \(M_j(t)\) are arbitrary and may not be orthogonal with respect to the discrete observation times \(t_i\). This is not necessarily a problem. However, naively sampling over the \(\mathcal{B}_i\) coefficients while ignoring the non-orthogonality of the basis will induce correlations between our samples. These spurious correlations are purely due to the choice of basis and will directly alter the coefficient distributions we infer, biasing our results. To be clear, this orthogonality condition is not equivalent to the basis functions \(M_j(t)\) being orthogonal with respect to the continuous variable \(t\). 

We can of course solve this issue by picking a more appropriate coordinate basis of functions \(H_j(t)\) which satisfy the orthogonality condition we care about:

\begin{align}
    \sum_{i=1}^n H_j(t_i)H_k(t_i) = \delta_{jk}.
\end{align}

These functions are defined point-wise and can be constructed via the eigenvectors of the matrix \(\mathbf{g}\):

\begin{align}
    \sum_{k=1}^m \mathrm{g}_{jk} e_{lk} = \lambda_l e_{lj},
\end{align}

where \(e_{kj}\) is the $j$-th component of the $k$-th eigenvector. These let us write the new basis \(H(t)\) in terms of the old basis \(M(t)\),

\begin{align}
    H_j(t) = \frac{1}{\sqrt{\lambda_j}}\sum_{k=1}^m e_{jk} M_k(t).
\end{align}

These new basis functions can then be used to express the model \(f(t)\),
\begin{align}
    f(t)
    &= \sum_{k=1}^{m} \mathcal{A}_k H_k(t),
\end{align} 
\begin{align}
    \mathcal{B}_k
    = \sum_{j=1}^{m} \frac{1}{\sqrt{\lambda_j}}\mathcal{A}_j e_{jk},
    \qquad
    \mathcal{A}_k
    = \sqrt{\lambda_k} \sum_{j=1}^{m} \mathcal{B}_j e_{kj}.
\end{align} 
The likelihood can then be rewritten in terms of the new orthonormal coordinate system:
\begin{align}
    P(\vec{x}\mid\vec{\mathcal{B}})
    &= \left(2\pi\sigma^2\right)^{-n/2} 
    \\ 
    &\exp{\left(-\frac{1}{2\sigma^2} \left[ {\vec{x \ }}^2 - \sum_{j=1}^{m} \left(2\mathcal{A}_j h_j - \mathcal{A}_j^2 \right)     \right]      \right),}
    \nonumber\\
    \vec{x \ }^2 &= \sum_{i=1}^n x_{i}^2,
    \\
    h_j &= \sum_{i=1}^n x_{i} H_j(t_i).
\end{align}
Samples are then drawn from an uninformative prior over the \(\mathcal{A}_i\) coefficients, and the corresponding \(\mathcal{B}_i\) coefficients values are calculated. Note that this doesn't mean the \(\mathcal{B}_i\) coefficients will be uncorrelated, only that the correlations won't be a result of sampling artifacts. Meaningful correlations appear most often when the observation times are not evenly spaced (which will always be true in the case of AGN observations).

The BFS is closely related to, but distinct from, the Lomb-Scargle periodogram. Lomb-Scargle fits a single sinusoid at each trial frequency by least squares, and for a single sinusoid it is the Bayesian sufficient statistic \citep{Bretthorst_1988,VanderPlas_2018}. Because each frequency is fit separately, the leakage between frequencies caused by gaps and uneven sampling is not removed, and the errors of the periodogram are strongly correlated from one frequency to the next \citep{VanderPlas_2018}. In the BFS all $2N_{freq}$ coefficients are fit jointly, so this leakage is accounted for by the off-diagonal terms of $F^{T}\Sigma^{-1}F$ (Appendix~\ref{sec:fourier-z}), and the Gaussian prior regularizes the otherwise ill-posed deconvolution of the window function. For even sampling and orthogonal basis functions the cross terms vanish and the BFS reduces to the discrete Fourier transform, up to the shrinkage from the prior. The output is also richer than a periodogram: a posterior for every coefficient together with their full covariance, rather than a single power per frequency.
\begin{figure*}
    \centering
    \includegraphics[width=1\linewidth]{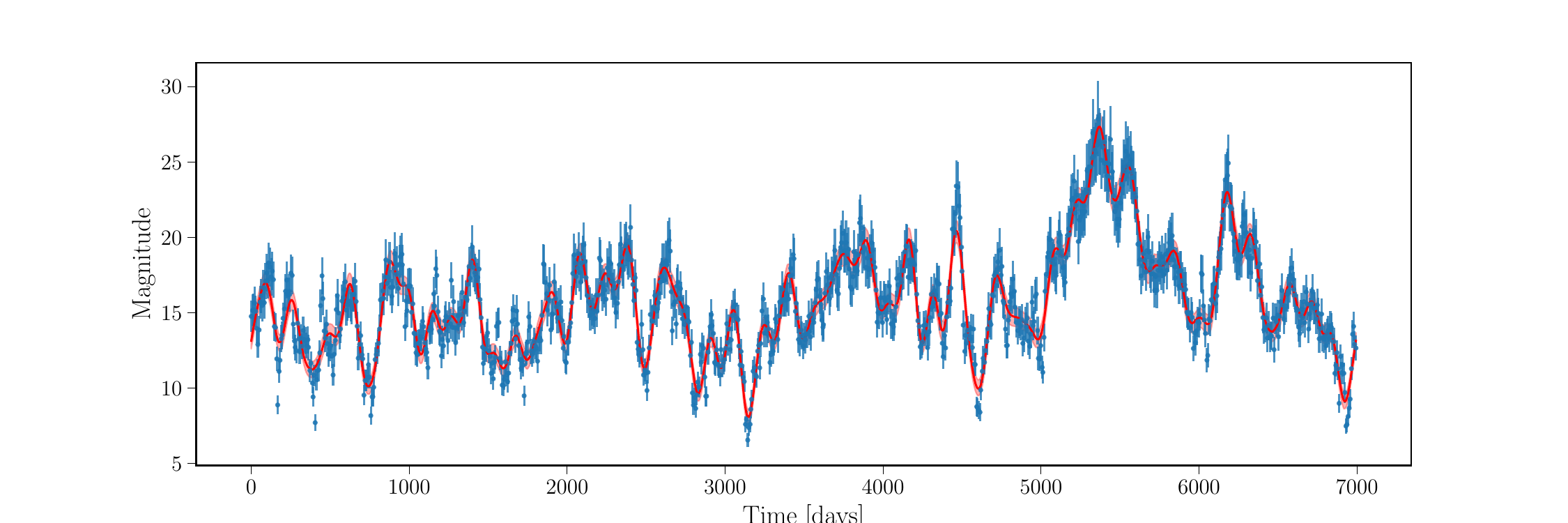}
    \caption{Plot of a simulated light curve with a 20 year observation baseline and 7 day cadence on average. Shown in red is the low frequency approximation inferred by the BFS analysis}.
    \label{fig:lc-inference}
\end{figure*}

\subsection{Karhunen-Loeve Expansion}

Stochastic processes are normally defined in the time domain, which can make assessing the statistics of a frequency domain signal a treacherous task. This has motivated the development of an equivalent representation of stochastic processes which can faithfully capture their statistical structure in the frequency domain. This problem is well-trod by mathematicians, from which we may borrow useful theorems. Essential to this work is the following statement.

Provided a stochastic process is wide-sense stationary, it admits a decomposition via the Karhunen-Loeve (KL) Theorem \citep{Ghanem_2003}.

As discussed in Section~\ref{sec: carma}, the wide-sense stationary property imposes two key restrictions: a time-invariant 1st moment; and a symmetric, time-shift invariant, and integrable covariance kernel. In the language of Hilbert space operators this kernel can be viewed as a compact, self-adjoint, Hilbert-Schmidt operator \citep{Lovitt_1924}. These operators are guaranteed to have a spectral decomposition of the form
\begin{align}
    K(t, s)
    &= \sum_{i=0}^{\infty} \lambda_i \psi_i(t) \psi_i(s).
\end{align}
The eigenfunctions \(\psi_i\) and eigenvalues \(\lambda_i\) of the kernel can be found by solving an associated homogeneous Fredholm integral equation of the Second Kind over the process' domain \(\left[0,\,T\right]\),
\begin{align} \label{eq:19}
    \int_{0}^{T} 
        K(t, s) \ \psi_i(s)
    \,ds
    &= \lambda_i \psi_i(t).
\end{align} 
Looking closely at this expression, one can see that despite the potent mathematical machinery at work, this problem amounts to a continuous analog of the classic eigenvalue problem. Here the function \(\psi_i\) plays the role a special vector that, when acted on by the operator \(K(t, s)\), is simply scaled by a constant factor. These special functions are fittingly called the eigenfunctions of the kernel \citep{Mercer_1909,Rasmussen_2006}, and finding them (along with their associated eigenvalues) is considered ``solving'' the integral equation.

Additionally, the set of eigenfunctions \(\{\psi_i\}\) for a wide-sense stationary kernel \(K(|t- s|)\) are orthonormal according to the standard $L2$ inner product over the domain \(\left[0,\,T\right]\),

\begin{align}
    \int_{0}^{T}  
        \psi_i(t) \ \psi_j(t)
    \,dt
    &= \delta_{ij}.
\end{align} 

This decomposition allows us to write realizations of a stochastic process \(G(t)\) as a sum of the \emph{deterministic} eigenfunctions \( \psi_i(t)\). These functions (accompanied by the square root of their eigenvalue) are each multiplied by mutually-uncorrelated, zero mean, and unit-variance random variables \( X_i \)

\begin{align} \label{eq:21}
    G(t)
    &= \sum_{i=0}^{\infty} \sqrt{\lambda_i} X_i \psi_i(t),
\end{align}

\begin{align}
    &\langle X_i\rangle = 0,
    &\langle X_i \ X_j \rangle
    = \delta_{ij}.
\end{align} 

The exact distribution of each random variable \( X_i \) is formally defined by the integral

\begin{align}
    X_i
    & \sim \frac{1}{\sqrt{\lambda_i}} \int_{0}^{T} 
        K(t, s) \ \psi_i(s)
    \,ds.
\end{align} 

However, if our stochastic process is a GP, the random variable \( X_i \) is distributed as a standard unit normal 

\begin{align}
    X_i \sim  \mathcal{N}(0, 1).
\end{align} 

The KL expansion of a stochastic process has a very desirable quality in the practical case of truncating the series after a finite number of terms.

It is optimal in the following sense:
\textit{
The generalized coordinate system defined by the eigenfunctions of the covariance kernel is optimal in the sense that the mean-square error resulting from a finite representation of the process is minimized.
}\citep{Ghanem_2003}

\subsubsection{Fourier Analysis} \label{sec:fourier-analysis}

The eigenfunctions \(\psi_i\) of a wide-sense stationary kernel are known to take the form of harmonic functions (i.e. linear combinations of complex exponentials) of various frequencies and with random phases and amplitudes \citep{Youla1957}. These frequencies (as well as the distributions of phase and amplitude) depend heavily on the kernel of the process and its hyperparameters. As such, they do not correspond to the basis functions we used in our BFS analysis, namely the sine and cosine functions of the Fourier-series model. However, because these Fourier series functions form a complete and orthonormal basis on the process domain \(\left[0,\,T\right]\), we can decompose each eigenfunction \(\psi_i\) in terms of our analysis basis functions. Concretely this means writing each as a Fourier series:
\begin{align} \label{eq:25}
    \psi_i (t)
    &= \sum_{n=0}^{N_{freq}} a_{n i}\cos \left(\frac{2\pi n t}{T}\right)  +  b_{n i} \sin \left(\frac{2\pi n t}{T}\right).
\end{align} 
Substitute this directly into Equation \eqref{eq:21}:
\begin{align}\label{eq: 26}
    G(t) 
    =& \sum_{i=0}^{\infty} \sqrt{\lambda_i} X_i
    \left(
    \sum_{n=0}^{N_{freq}} a_{n i}\cos \left(\frac{2\pi n t}{T}\right)  +  b_{n i} \sin \left(\frac{2\pi n t}{T}\right)
    \right).
\end{align}
By swapping the order of the summations, we can focus on a single frequency of the realization,
\begin{align}
\begin{aligned} \label{eq:27}
    G_n(t) 
    =& \sum_{i=0}^{\infty} \sqrt{\lambda_i} X_i \
    a_{n i}\cos \left(\frac{2\pi n t}{T}\right)  
    \\
    &+  \sum_{i=0}^{\infty}\sqrt{\lambda_i} X_i  \ b_{n i} \sin \left(\frac{2\pi n t}{T}\right),
    \\
    =& \sum_{i=0}^{\infty} A_{n i}\cos \left(\frac{2\pi n t}{T}\right)  
    +  \sum_{i=0}^{\infty} B_{n i} \sin \left(\frac{2\pi n t}{T}\right).
\end{aligned}
\end{align}
Despite the fact that both \(A_{n i}\) and \(B_{n i}\) are scalar multiples of the same random variable \(X_i\), for the moment we will treat them as if they were perfectly correlated but distinct random variables. Treating them as distinct lets us describe each KL term by a two-dimensional normal distribution with a singular covariance matrix, so that the sum over the independent KL terms becomes a sum of independent two-dimensional normal vectors. No approximation is involved: the degenerate distribution encodes the exact correlation between \(A_{n i}\) and \(B_{n i}\). That is, their joint distribution is a degenerate multivariate normal. This can be visualized as a distribution over the 2-D plane, whose probability density is constrained to lie entirely on the line \(y=\frac{A_{n i}}{B_{n i}}x\). Now there are two normally distributed random variables for each term in this summation: 
\begin{align}
    & A_{n i} \sim  \mathcal{N} \Bigl(0,  \ \lambda_i  a^2_{n i}\Bigr),\\
    & B_{n i} \sim  \mathcal{N} \Bigl(0,  \ \lambda_i  b^2_{n i}\Bigr).
\end{align} 

The joint distribution is then a 2-D normal distribution with zero mean and a singular covariance matrix \(\mathbf{\Phi}_{n i} \),
\begin{equation}
\begin{aligned}
    \mathbf{\Phi}_{n i} &=
\begin{bmatrix}
\langle A_{n i}A_{n i}\rangle & \langle A_{n i}B_{n i}\rangle
 \\
\langle B_{n i}A_{n i}\rangle & \langle B_{n i}B_{n i}\rangle
\end{bmatrix}\\
&=
\begin{bmatrix}

\lambda_i a_{n i}^2 & \lambda_i a_{n i} b_{n i}
 \\
\lambda_i a_{n i} b_{n i} & \lambda_i b_{n i}^2

\end{bmatrix}
\end{aligned}
\end{equation}
Because the random variables \(X_i\) for each KL term are mutually independent, performing the summation over eigenfunctions \(\psi_i\) amounts to finding the distribution of many 2-D normal random vectors added together. This can be shown to be another 2-D normal distribution whose covariance matrix is the element-wise sum of each individual covariance matrix. This new matrix $\mathbf{\Phi}_n$, 
\begin{equation}
\begin{aligned}
\mathbf{\Phi}_n&=
\begin{bmatrix}
\displaystyle \sum_{i=0}^{\infty} \lambda_i a_{n i}^2 & \displaystyle \sum_{i=0}^{\infty} \lambda_i a_{n i} b_{n i}
 \\[5mm]
\displaystyle \sum_{i=0}^{\infty} \lambda_i a_{n i} b_{n i} & \displaystyle \sum_{i=0}^{\infty} \lambda_i b_{n i}^2
\end{bmatrix},\\
&=
\begin{bmatrix}
\langle A_{n}A_{n}\rangle & \langle A_{n}B_{n}\rangle
 \\
\langle A_{n}B_{n}\rangle & \langle B_{n}B_{n}\rangle
\end{bmatrix},
\end{aligned}
\end{equation}
is no longer degenerate, i.e. $|\mathbf{\Phi}_n|>0$.
The subscript \(n\) denotes the \(n\)-th frequency bin. Interestingly, this distribution is (in general) not circularly symmetric. In principle this means that realizations of the $n$-th frequency are allowed to have a preferred phase. 

It may be tempting to stop here and assume that the Fourier coefficients of different frequency bins are uncorrelated with each other; however, the KL decomposition allows us to exactly quantify correlations between the coefficients of our analysis frequency bins. To see this we can write the full (\(2N_{freq} \times 2N_{freq}\)) covariance matrix of the Fourier-coefficient distribution. 

Looking at Equation \eqref{eq: 26}, we can see that \underline{all} the Fourier-series coefficients of the $i$-th eigenfunction are scalar multiples of the same random variable \(X_i\). Once again, we can treat each of these coefficients as if they were distinct, perfectly-correlated random variables. The joint distribution is a \(2N_{freq}\)-dimensional multivariate normal with a degenerate covariance matrix. Summing across all eigenfunctions in the same way as the single frequency case, we find that the joint distribution of all the \(2N_{freq}\) coefficients is a multivariate normal with the \underline{dense} covariance matrix \(\mathbf{\Phi}\),
\begin{equation} \label{eq:34}
\begin{aligned}
    \mathbf{\Phi} 
    =
\begin{bmatrix}
\Phi_{AA} & \Phi_{AB}
 \\
\Phi_{BA} & \Phi_{BB}
\end{bmatrix}.
\end{aligned}
\end{equation}
The elements of this matrix are block matrices of the following form:
\begin{align*}
    \Phi_{AA}
    &=\!\!
\begin{bmatrix}
\langle A_1 A_1 \rangle&\langle A_1 A_2 \rangle&\cdots &\langle A_1 A_{N_{freq}} \rangle \\
\langle A_2 A_1 \rangle&\langle A_2 A_2 \rangle&\cdots &\langle A_2 A_{N_{freq}} \rangle \\
\vdots & \vdots &\ddots &\vdots \\
\langle A_{N_{freq}} A_1 \rangle&\langle A_{N_{freq}} A_2 \rangle&\cdots &\langle A_{N_{freq}} A_{N_{freq}} \rangle \\
\end{bmatrix}\!,\\
    \Phi_{BB}
    &=\!\!
\begin{bmatrix}
\langle B_1 B_1 \rangle&\langle B_1 B_2 \rangle&\cdots &\langle B_1 B_{N_{freq}} \rangle \\
\langle B_2 B_1 \rangle&\langle B_2 B_2 \rangle&\cdots &\langle B_2 B_{N_{freq}} \rangle \\
\vdots & \vdots &\ddots &\vdots\\
\langle B_{N_{freq}} B_1 \rangle&\langle B_{N_{freq}} B_2 \rangle&\cdots &\langle B_{N_{freq}} B_{N_{freq}} \rangle \\
\end{bmatrix}\!,\\
    \Phi_{AB}
    & =\!\!
\begin{bmatrix}
\langle A_1 B_1 \rangle&\langle A_1 B_2 \rangle&\cdots &\langle A_1 B_{N_{freq}} \rangle\\
\langle A_2 B_1 \rangle&\langle A_2 B_2 \rangle&\cdots &\langle A_2 B_{N_{freq}} \rangle\\
\vdots & \vdots &\ddots &\vdots\\
\langle A_{N_{freq}} B_1 \rangle&\langle A_{N_{freq}} B_2 \rangle&\cdots &\langle A_{N_{freq}} B_{N_{freq}} \rangle\
\end{bmatrix}\!.
\end{align*}
Note that $\Phi_{AB}={\Phi^{T}_{BA}}$, which can be shown from the symmetry of \(\mathbf{\Phi}\).

For the commonly made assumption of frequency independence to hold, these block matrices composing \(\mathbf{\Phi}\) must be strictly diagonal, with zero correlation between coefficients of different frequencies. If we do not impose any assumptions on the structure of \(\mathbf{\Phi}\), the coefficients of any particular frequency will generally be correlated with those of all other frequency bins. 

Use of this frequency-domain representation, of course, presumes one is able to solve the Fredholm integral equation (Equation \eqref{eq:19}) for the kernel of interest. Finding such solutions for a general kernel is prodigiously difficult, and unfortunately there is no known method by which one can always find solutions analytically \citep{Ghanem_2003}.

CARMA kernels are an exception in this regard. Work by \citet{Youla1957} outlines a method for finding the exact solutions to all CARMA kernels, however the required calculations escalate dramatically as the order of the models increases, limiting its applicability. Future work will employ well known numerical techniques to find the frequency domain representation of the higher order CARMA kernels. In this paper we consider only the \carma(1, 0) (DRW) process as a demonstration of the utility of these frequency-domain methods; higher orders are left to future work.

\subsubsection{Example: \drw} \label{sec:drw-example}
The particular integral equation associated with the \carma(1, 0) or \drw process is

\begin{align}
    \int_{0}^{T} 
        \sigma^2 \ e^{-\tfrac{\lvert t - t^{\prime} \rvert}{\tau}} \ \psi_i(t^{\prime})
    \,dt^{\prime}
    &= \lambda_i \psi_i(t)\;.
\end{align} 
This equation can be solved analytically, and the eigenfunctions are known \citep{Ghanem_2003,LeMaitre_2010, Youla1957}. These can be grouped into even and odd trigonometric functions of specific frequencies. The frequencies can themselves be found as roots of an associated transcendental equation. Because the solutions of such equations cannot be found exactly, numerical methods must be used to find each root.

The even solutions are defined as
\begin{align}
    \psi_i^e(t)
    = a_i^e \cos \bigl(\omega_i^e t \bigr) + b_i^e \sin \bigl(\omega_i^e t \bigr),
\end{align}
which has coefficients given by
\begin{align}
    a_i^e &= \frac{\cos \bigl(\omega_i^e \frac{T}{2}\bigr)}{\sqrt{\frac{T}{2} + \frac{1}{2\omega_i^e}\sin(\omega_i^e T)}}\\
    b_i^e &= \frac{ \sin \bigl(\omega_i^e \frac{T}{2}\bigr)}{\sqrt{\frac{T}{2} + \frac{1}{2\omega_i^e}\sin(\omega_i^e T)}}.
\end{align} 
The frequencies \(\omega_i^e\) are defined as the roots of the equation
\begin{align}
    \quad \cos\Bigl(\omega_i^e \frac{T}{2}\Bigr) - \tau \omega_i^e\sin \Bigl(\omega_i^e \frac{T}{2}\Bigr) = 0.
\end{align} 

The odd solutions are defined similarly as
\begin{align}
    \psi_i^o(t)
    = a_i^o \cos \bigl(\omega_i^o t \bigr) + b_i^o \sin \bigl(\omega_i^o t \bigr),
\end{align}
with coefficients given by
\begin{align}
    a_i^o &= \frac{- \sin \bigl(\omega_i ^o \frac{T}{2}\bigr)}{\sqrt{\frac{T}{2} - \frac{1}{2\omega_i^o}\sin(\omega_i^o T)}}\\
    b_i^o &= \frac{ \cos \bigl(\omega_i^o \frac{T}{2}\bigr)}{\sqrt{\frac{T}{2} - \frac{1}{2\omega_i^o}\sin(\omega_i^o T)}}.
\end{align} 
The frequencies \(\omega_i^o\) are defined as the roots of the equation
\begin{align}
     \quad \tau \omega_i^o\cos\Bigl(\omega_i^o \frac{T}{2}\Bigr) + \sin \Bigl(\omega_i^o \frac{T}{2}\Bigr) = 0.
\end{align} 

Both solutions share the same equation for their corresponding eigenvalues:
\begin{align}
    \lambda_i
    &= \frac{2\tau\sigma^2}{1+(\omega_i \tau)^2}.
\end{align} 
Since both families share the same eigenvalue formula, which decreases monotonically with frequency, we can do away with the distinction between the even and odd solutions, \(\psi_i^e\) and \(\psi_i^o\), by sorting them in order of their frequency \(\omega_i\), which orders them by decreasing eigenvalue. An important thing to remember here is that even though these solutions \( \psi(t) \) are trigonometric functions, their frequencies are determined by the kernel hyperparameters and are not equal to those we use in our analysis. However, we can project each eigenfunction onto our analysis basis as per Equation \eqref{eq:25}. In practice, we will take the eigenfunctions and decompose each of them in terms of our \(2N_{freq}\) analysis functions.

Now we can use Equation \eqref{eq:27} to write the realizations of a \(K\)-th order KL approximation to the \(n\)-th frequency of a \drw process:
\begin{align}
    G_n(t) 
    =& A_{n}\cos \Bigl(\frac{2\pi n t}{T}\Bigr)  +  B_{n} \sin \Bigl(\frac{2\pi n t}{T}\Bigr),\\
    A_{n} = & \sum_{i=0}^{K} \sqrt{\frac{2\tau\sigma^2}{1+(\omega_i \tau)^2}} \ R_{i} \Bigl(\frac{2\pi n}{T}\Bigr)X_i,\\
    B_{n} = & \sum_{i=0}^{K} \sqrt{\frac{2\tau\sigma^2}{1+(\omega_i \tau)^2}} \ I_{i} \Bigl(\frac{2\pi n}{T}\Bigr)X_i.
\end{align}
The functions \(R_i\left(\tfrac{2\pi n}{T}\right)\) and \(I_i\left(\tfrac{2\pi n}{T}\right)\) give the contribution of \( \psi_i (t) \) to the $n$-th frequency term of our Fourier series. \footnote{See Appendix \ref{sec:proj-freq} for a detailed derivation of these functions.}

We know from Equation \eqref{eq:34} that these coefficients are drawn from a \(2N_{freq}\)-dimensional multivariate Gaussian distribution whose covariance matrix \( \mathbf{\Phi}\) with the following entries:

\begin{align}
    &\langle A_n A_n \rangle  = \sum_{i=0}^{K}\lambda_i\ R_i \left(\frac{2\pi n}{T}\right)^2,
    \\
    &\langle B_n B_n \rangle  = \sum_{i=0}^{K}\lambda_i\ I_i \left(\frac{2\pi n}{T}\right)^2,
    \\
    &\langle A_n A_m \rangle  = \sum_{i=0}^{K}\lambda_i \ R_i \left(\frac{2\pi n}{T}\right)R_i \Bigl(\frac{2\pi m}{T}\Bigr),
    \\
    &\langle B_n B_m \rangle  = \sum_{i=0}^{K}\lambda_i \ I_i \left(\frac{2\pi n}{T}\right)I_i \Bigl(\frac{2\pi m}{T}\Bigr),
    \\
    &\langle A_n B_m \rangle  = \sum_{i=0}^{K}\lambda_i \ R_i \left(\frac{2\pi n}{T}\right)I_i \left(\frac{2\pi m}{T}\right).
\end{align}

\subsection{Inference Statistics} \label{sec:infer-stat}

\subsubsection{Gaussian Posterior of the Fourier Coefficients}

\begin{figure}
    \centering
    \includegraphics[width=1\linewidth]{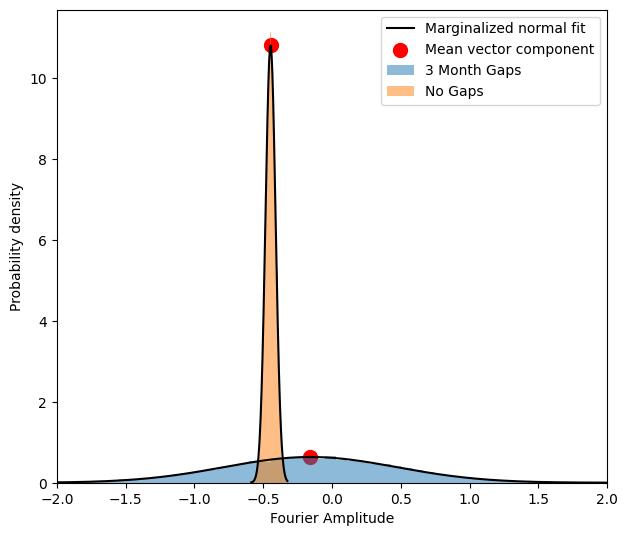}
    \caption{The marginal posterior distribution of a single Fourier coefficient. This broadens significantly after 3 month annual gaps are added. Both are very well approximated by a Gaussian distribution regardless. The red dot marks the mean vector component of a multivariate Gaussian fit over all Fourier coefficients. Larger gaps further broaden the posteriors.}
    \label{fig:coeff-posterior}
\end{figure}

\begin{figure}
    \centering
    \includegraphics[width=1\linewidth]{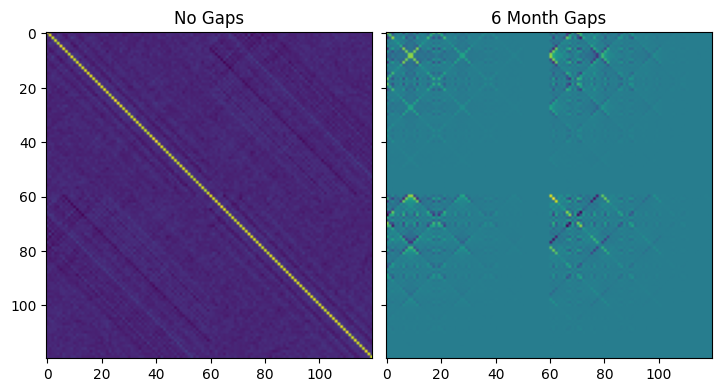}
    \caption{Maximum likelihood covariance matrix of the Fourier coefficients. Without gaps this is mostly diagonal with negligible correlations between frequencies. The addition of seasonal gaps induces significant correlations.}
    \label{fig:fourier-cov}
\end{figure}

The marginalized posteriors of each Fourier-series coefficient match a normal distribution (Figure~\ref{fig:coeff-posterior}). This is expected: in the BFS analysis the likelihood of the data is Gaussian, the model is linear in the coefficients, and the prior on the coefficients is Gaussian, so their joint posterior is exactly a multivariate normal distribution. Sampling is the general route to this posterior, and it remains valid for priors that are not Gaussian, such as bounded or hierarchical priors, for which the posterior need not be normal. In this work we carried out the full BFS analysis, sampling the $2N_{freq}$ Fourier coefficients with the no-U-turn sampler (NUTS; \citealt{Hoffman_2014}), and summarized the samples by the maximum-likelihood $2N_{freq}$-dimensional multivariate normal fit to them, i.e., their sample mean and covariance, with $N_{freq}$ the number of frequencies used in the analysis:
\begin{align} \label{eq: 58}
    P(\vec{a}\mid\vec{x})
    &= \frac{1}{\sqrt{|2\pi\mathbf{A}|}} e^{-\frac{1}{2} (\vec{a}-\vec{\mu})^{T} \mathbf{A}^{-1} (\vec{a}-\vec{\mu})}.
\end{align}    
Here \(\vec{a}\) is a vector of the cosine and sine coefficients, \(\vec{\mu}\) is the mean vector around which they are distributed, and \(\mathbf{A}\) is their covariance matrix. Correlations between coefficients are strongly affected by gaps in the time series data (Figure~\ref{fig:fourier-cov}). We do not assume \(\mathbf{A}\) is of any particular form.

For Gaussian priors the mean and covariance also have a closed form, $\mathbf{A} = (F^{T}\Sigma^{-1}F + S^{-1})^{-1}$ and $\vec{\mu} = \mathbf{A}F^{T}\Sigma^{-1}\vec{x}$, where $F$, $\Sigma$, and $S$ are the quantities defined in Appendix~\ref{sec:fourier-z}. This is the conditional distribution of the coefficients used as the coefficient step of Gibbs sampling in pulsar timing \citep{Laal_2023}, and the mean and covariance used to whiten the coefficient posterior before sampling it \citep{Gundersen_2026}. In those analyses the prior variance of each bin is itself a parameter, so the conditional is only one step of the full inference. Here the prior is fixed and broad, there are no prior hyperparameters to sample, and this conditional is the complete posterior. \citet{Gundersen_2026} also note that analytic treatment of the coefficients is possible only because the Gaussian prior is conjugate to the Gaussian likelihood, so non-Gaussian priors require sampling. We use this as a test of the sampling: for simulated light curves with between $\sim$170 and $\sim$2000 observations, with and without seasonal gaps, the sample mean and covariance agree with the closed-form solution to within the statistical uncertainty of the sampled estimates. The closed form requires only a single linear solve of dimension $2N_{freq}$, which takes of order a millisecond or less and is roughly three orders of magnitude faster than sampling the same posterior, in addition to being free of Monte Carlo noise in $\vec{\mu}$ and $\mathbf{A}$. Sampling is therefore most valuable when other priors are chosen; when the priors are Gaussian, the analytic solution gives the same result accurately and much more quickly. For non-Gaussian priors the normal form in Equation~\eqref{eq: 58} would again be an approximation to the sampled posterior, and should be checked.

From the Karhunen-Loeve Expansion we can obtain the probability of \(\vec{a}\) given a particular stochastic process. As was shown in the previous section, in the case of a wide-sense stationary GP this will always be a \(2N_{freq}\)-dimensional \underline{zero mean} multivariate normal distribution with a \underline{dense} covariance matrix \(\mathbf{\Phi}\). The form of the process' kernel function, \(K(\vec{\theta})\), defines a parametrization of the covariance matrix. Every set of hyperparameters \(\vec{\theta}\) corresponds to a specific covariance matrix \(\mathbf{\Phi}\). Realizations of this GP are draws from the distribution that \(\mathbf{\Phi}\) defines:
\begin{align}\label{eq: 59}
KL&: \vec{\theta} \rightarrow \mathbf{\Phi}, \nonumber\\
    P(\vec{a}\mid\vec{\theta)} 
    &= \frac{1}{\sqrt{\lvert2\pi\mathbf{\Phi}\rvert}} e^{-\frac{1}{2} \vec{a}^{T} \mathbf{\Phi^{-1}} \vec{a}}.
\end{align} 
From these two observations we can derive the probability of observing the time-domain data \(\vec{x}\) given a set of hyperparameters \(\vec{\theta}\) (i.e. the likelihood) completely analytically.

\subsubsection{Likelihood} \label{sec:likelihood}

In the following section we derive an exact analytic expression for the likelihood of the proposed method. This function describes the probability of the data \(\vec{x}\) given the GP hyperparameters \(\vec{\theta}\). The distribution we would like to find is then \(P(\vec{\theta}\!\mid\!\vec{x})\), which is well known in the time domain \citep{Rasmussen_2006}. Using Equations~\eqref{eq: 58} and \eqref{eq: 59} we can rewrite this distribution to be solely in terms of the frequency content of the data. 

First we are always free to insert an identity,
\begin{align} \label{eq:60}
    P(\vec{x} \vert \vec{\theta}) 
    &= \int_{-\infty}^{\infty} P(\vec{x} \vert \vec{a}) P(\vec{a} \vert \vec{\theta}) \ d\vec{a}.
\end{align} 
By Bayes' Theorem we may replace \(P(\vec{x}\mid\vec{a})\) with an expression involving Equation~\eqref{eq: 58},
\begin{align}
    P(\vec{x}\mid\vec{a}) 
    &= \frac{P(\vec{a}\mid\vec{x}) P_{\vec{a}}(\vec{x})}{P(\vec{a})},
\end{align} 
where \(P_{\vec{a}}(\vec{x})\!\!=\!\!\int \!P(\vec{x}\!\mid\!\vec{a})P(\vec{a})\,d\vec{a}\) is the evidence for the truncated Fourier-series model (Appendix~\ref{sec:fourier-z}), and then insert this into Equation \eqref{eq:60} to arrive at 
\begin{align} \label{eq: 57}
    P(\vec{x} \mid \vec{\theta}) 
    &= P_{\vec{a}}(\vec{x}) \int_{-\infty}^{\infty} \frac{P(\vec{a} \mid \vec{x})P(\vec{a} \mid \vec{\theta})}{P(\vec{a})}  \ d\vec{a}.
\end{align}

 The term \(P(\vec{a}\!\mid\!\vec{x})\) is the probability of a set of Fourier coefficients \(\vec{a}\) given the data \(\vec{x}\). The term \(P(\vec{a}\!\mid\!\vec{\theta})\) is the probability of a set of Fourier coefficients \(\vec{a}\) given the GP hyperparameters \(\vec{\theta}\). We have  demonstrated that these terms are multivariate Gaussian distributions. Finally the term \(P(\vec{a})\) is the prior on the Fourier coefficients \(\vec{a}\) and is chosen during the BFS analysis. Here we use a uninformatively broad, zero mean, multivariate normal distribution in the manner of~\mbox{\citet{Lentati_2013}}. Namely, this prior is chosen to be wide enough as to be effectively constant over the region where the numerator of this integral has any appreciable probability density.

Given the domain of integration and the well studied properties of Gaussian distributions we can evaluate the integral exactly. We first note that products and quotients of Gaussian distributions are also Gaussian distributions, only scaled by an additional constant factor. The general expression for this can be found in Appendix~\ref{sec:combined-gauss}, adapted from \citep{HernandezLobato_2010}. In our case it simplifies to the following:

\begin{align} \label{eq:63}
\frac{N(\vec{\mu} , \ A) N(0 , \ \Phi) } {N(0 , \ S)} 
    &=  z_0N(\vec{m} , \ V).
\end{align}

The terms \(z_0 , \ \vec{m},\) and \(V\) are defined in Appendix \ref{sec:combined-gauss}.

Now we plug this into our expression for the likelihood,
\begin{align}
\begin{aligned}
    P(\vec{x} \mid \vec{\theta}) 
    &= P_{\vec{a}}(\vec{x})\int_{-\infty}^{\infty}  z_0N(\vec{m} , \ V)  \ d\vec{a},
    \\
    &= z_0P_{\vec{a}}(\vec{x})\int_{-\infty}^{\infty}N(\vec{m} , \ V)  \ d\vec{a}.
\end{aligned}
\end{align} 
Noting that normal distributions are normalized, the integral is trivially equal to 1:
\begin{align}
    P(\vec{x} \mid \vec{\theta}) 
    &= z_0P_{\vec{a}}(\vec{x}).
\end{align}
The term \(P_{\vec{a}}\left(\vec{x}\right)\) is the evidence for the truncated Fourier series model. That is, the probability of the observed data \(\vec{x}\) given \underline{any and all} sets of Fourier coefficients \(\vec{a}\).  More explicitly it is the following integral over Fourier coefficients,
\begin{align}
    P_{\vec{a}}\left(\vec{x}\right) 
    &= \int_{-\infty}^{\infty} P(\vec{x}\mid\vec{a})
        P(\vec{a}) \,d\vec{a}.
\end{align}

The term \(P(\vec{x} \mid \vec{a})\) is the likelihood of the data \(\vec{x}\) that was used in the BFS analysis. Given the GP prescription, each data point \(x_i\) is assumed to be independent and Gaussian. Therefore, the joint distribution is a multivariate Gaussian with diagonal covariance matrix \(\Sigma\) and mean vector \(\vec{f}\). This mean vector denotes the value of the truncated Fourier series model evaluated at each observation time. The term \(P(\vec{a})\) is the prior placed on the Fourier coefficients; another uninformatively broad, zero mean, multivariate normal distribution. 

As previously stated, the product of Gaussian distributions is a scaled Gaussian distribution. However this case is complicated by the fact that these two distributions are not of the same dimension, leading to a notably more complex calculation (detailed in Appendix \ref{sec:fourier-z}). Despite the dimensional mismatch, we find that the closed form analytic evidence of the truncated Fourier-series model is still a multivariate Gaussian.

Though tedious to write down, this result is an exact and properly normalized expression for the likelihood:

\begin{widetext}
\begin{align}
    P(\vec{x} \mid \vec{\theta}) =  \frac{e^{\frac{1}{2} \vec{\mu}^{T}
    \big( A^{-1}(A^{-1} + \Phi^{-1} - S^{-1})^{-1}A^{-1} \ - \ A^{-1}\big)\vec{\mu}}}{\sqrt{(2\pi)^{N_t}|\Sigma||A||\Phi||F^T\Sigma^{-1}F + S^{-1} ||A^{-1} +  \Phi^{-1} - S^{-1}|}} 
    e^{\frac{1}{2}\vec{x}^T\bigg(\Sigma^{-1}F(F^T\Sigma^{-1}F + S^{-1})^{-1}F^T\Sigma^{-1} \ - \ \Sigma^{-1}\bigg)\vec{x}}.
\end{align}
\end{widetext}

\subsection{Spurious Detection Statistics} \label{sec:detect-stat}

In searches for AGN periodicity, the null hypothesis is one where the observed measurements are purely a result of the inherent stochastic variability within the accretion disk. In this case ``the measurement'' is not strictly speaking the luminosity at each observation time, rather it is the power of periodicity at the frequency of interest. When evaluating whether or not to reject the null hypothesis, an important metric is false-alarm probability or the p-value of our signal. This number (bounded between \(0\) and \(1\)) represents the probability that the null hypothesis would generate a measurement value that is equal-to or greater-than the observed measurement value. To do this exactly, one needs the probability distribution that the null hypothesis draws its measurement values from. In this context, the null hypothesis we are considering is a DRW process, and to calculate p-values we must find the probability distribution of power at some frequency. 

This has proven itself a difficult task, not least of which is the fact that the DRW process is defined in the time domain while the value of interest is defined in the frequency domain. Despite this, methods have been developed in the literature to estimate the p-values of promising periodicities in AGN observations \citep{2005A&A...431..391V,Vaughan_2010,Vaughan_2016,Bertassi_2026}. Numerical methods often require the simulation and analysis of hundreds of thousands of DRW realizations, making the process computationally intensive \citep{2013MNRAS.433..907E,Vaughan_2016,Huijse_2026}. 

In the following section we will derive an exact, analytic expression for the distribution of power at each frequency.

\subsubsection{Distribution of Power}\label{sec: power-dist}

The Karhunen-Loeve expansion demonstrates that the joint distribution of a single frequency bin's sine and cosine coefficients (\(A\) and \(B\)) is a zero mean 2-D Gaussian. When searching for periodicity however, including both coefficients is not necessary as the actual quantity of interest is the distribution of \underline{power} at each frequency. That is, how the squared modulus of a 2-D Gaussian random vector is distributed.

If the 2-D Gaussian of $(A, B)$ is cylindrically symmetric, the power is simply a scaled \( \chi^2\) distribution with 2 degrees of freedom. Unfortunately, we have seen that the covariance matrix of the Gaussian, \( \Phi_n \), is not exclusively diagonal, nor are \(A\) and \(B\) necessarily of equal variance. In that case the power follows a generalized \(\chi^2\) distribution. While theoretically interesting, the generalized \(\chi^2\) distribution has no known closed analytic form and is numerically challenging to use in an analysis. However, because \(A\) and \(B\) are specifically \underline{zero mean}, the distribution of power is a somewhat special case of the generalized \(\chi^2\) distribution, and we can wrench free an analytic closed form expression.

Through diagonalization of \(\Phi_n\), we can re-express the 2-D Gaussian in terms of two independent normal random variables with variance \(\sigma_a^2\) and \(\sigma_b^2\) respectively. Being independent, the distribution of each variable's squared modulus is a scaled \(\chi^2\) distribution with one degree of freedom. Thus, the power $\rho^2 \equiv A^2 + B^2$, the squared modulus of the whole 2-D vector, is distributed as the linear combination of two \(\chi^2\) random variables, each with one degree of freedom,
\begin{align}
    \rho^2 \sim \sigma_a^2  \ \chi^2 \ + \ \sigma_b^2 \ \chi^2.
\end{align}
This distribution is known exactly, being closely related to the Hoyt distribution \citep{Bausch_2013},
\begin{equation} \label{eq:39}
    P(\rho^2) = \!\!\frac{1}{2\sqrt{\sigma_a^2\sigma_b^2}} e^{\left(-\frac{\sigma_a^2 + \sigma_b^2}{4\sigma_a^2\sigma_b^2}\rho^2\right)} I_0 \!\left(\frac{\sigma_b^2-\sigma_a^2}{4\sigma_a^2\sigma_b^2}\rho^2\right)\;,
\end{equation}
where \(I_0(z)\) is the \(0\)-th order modified Bessel function of the first kind. Note that in the case where realizations of this frequency have no preferred phase, \(\sigma_a^2\) and \(\sigma_b^2\) are equal and the distribution of power reduces to a scaled \(\chi^2\) distribution with two degrees of freedom.  More details on this behavior can be found in Appendix~\ref{sec:power-lim}.

\subsubsection{Calculating p-values}\label{sec: p-values}

We define our p-values as the following integral of the probability density function,
\begin{align} \label{eq:40}
\begin{aligned}
     p  &=  1-CDF(\rho^2),
    \\
    &= \int_{\rho^2}^{\infty} P(\rho'^2) \ d(\rho'^2).
\end{aligned}
\end{align}
In order to calculate the p-value of a measurement one would ideally evaluate the cumulative distribution function (CDF) of the null hypothesis. Despite having an analytic expression, definite integrals of Bessel functions are extremely challenging to evaluate symbolically \citep{Rosenheinrich_2019} and thus will not be explored further. Numerical integration methods will be used instead.

Because the BFS and KL analyses return posterior distributions rather than point estimates, we compute posterior predictive $p$-values \citep{Meng_1994,Gelman_1996}: the tail probability of Equation~\eqref{eq:40} is evaluated for posterior samples of the coefficients and of the DRW parameters and then averaged over the samples. The Bayesian p-value is then the average over the collection of sample p-values \citep{Meng_1994,Gelman_1996}. This can be repeated for all frequencies, giving a separate p-value for each. These per-frequency p-values can be further combined into a global statistic, however doing so one should be careful to take into account the cross-frequency correlations contained by $\Phi$. This is was left for future work.

Calculating the p-value for a frequency other than those used in the BFS analysis can be done by first projecting the Karhunen-Loeve expansion terms onto a single sinusoid with the frequency of interest \footnote{Detailed in appendix \ref{sec:proj-freq}}. This yields a covariance matrix for the coefficients at that frequency, which (when diagonalized) can be used in Equation \eqref{eq:39}. Samples of the best fit sinusoid coefficients are then drawn, and the calculation described above is repeated. It's worth noting here that modeling the data as a Fourier series is an arbitrary choice, and it's entirely possible to use other waveforms of interest as the basis of the analysis. For example one may look to test the significance of the decidedly non-sinusoidal luminosity variations of self-lensing flares \citep{Davelaar_2022}. This would entail the exact same process as the single frequency p-value, only now you must project the Karhunen-Loeve expansion terms onto the waveform in question. 

\begin{figure*}
    \centering
    \includegraphics[width=1\linewidth]{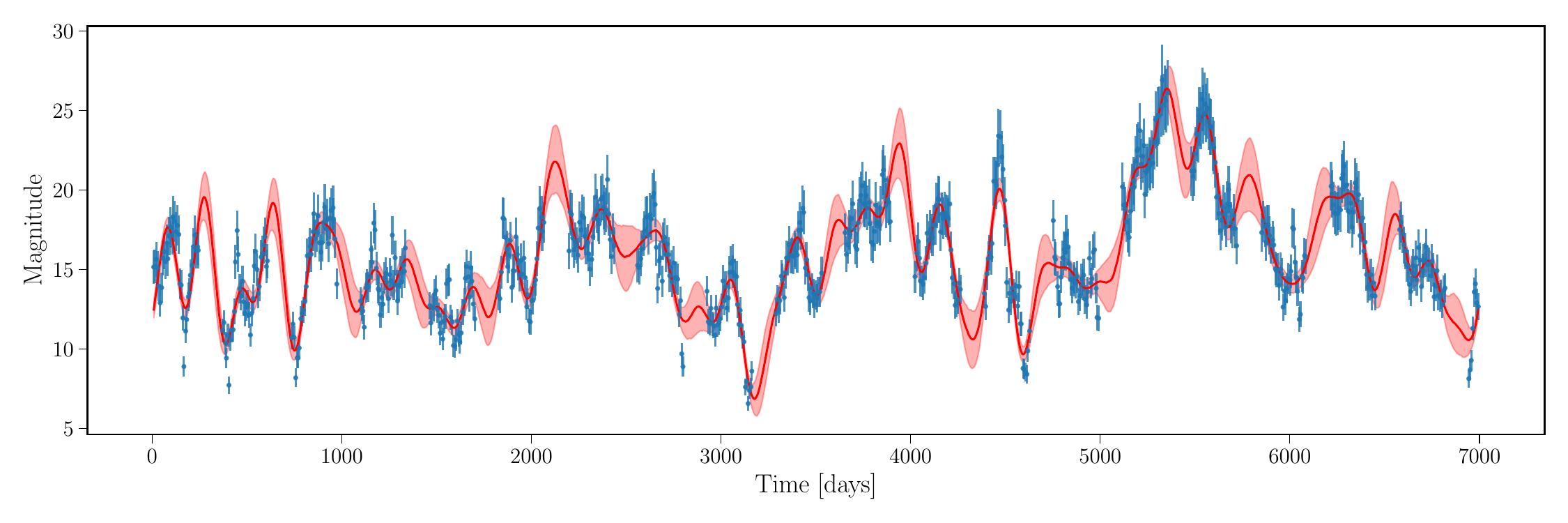}
    \caption{Simulated light curve with same parameters as figure 1 with yearly 4-month gaps. Shown in red is the the BFS inference between observations}.
    \label{fig:gap-inference}
\end{figure*}

\section{Simulations} \label{sec: sim}
In practice the analysis has three steps: (i) \texttt{ANGST} samples the
Fourier coefficients of each light curve (Section~\ref{sec:bfs}); (ii) these
samples are compressed to a multivariate normal (Equation~\eqref{eq: 58});
(iii) this Gaussian is the data for the KL likelihood (Section~\ref{sec:likelihood}), from which we infer the DRW parameters and $p$-values.

We carry out a set of simulation and recovery analyses using a brand new, GPU-accelerated data analysis package built for these types of AGN light curve analyses, the AGN Next-Generation Survey Toolkit\footnote{The code can be found at \url{https://github.com/hazgrav/angst-public}} \texttt{ANGST}. \texttt{ANGST} implements light-curve simulation, Fourier-coefficient sampling, and the KL likelihood in JAX \citep{jax2018github} for GPU execution. As mentioned in Section~\ref{sec:infer-stat}, rather than just fitting for power, the KL method we have outlined works best if we fit for a full set of Fourier coefficients over the analysis frequencies, along with the covariance matrix for those coefficients. We sample the coefficients with the no-U-turn sampler (NUTS; \citealt{Hoffman_2014}) as implemented in \texttt{NumPyro} \citep{2019arXiv191211554P}, using a broad Gaussian prior on the orthogonalized amplitudes. We then use the coefficients from that analysis as the \emph{data} for the KL analysis. 

In order to realistically simulate AGN light curves, we take into account the observing properties of future optical surveys, like the Legacy Survey of Space and Time (LSST) being carried out by the Vera Rubin Observatory. Observational cadences will not be uniform over the sky and can be subject to change \citep{Bianco_2022}. For this work we choose to follow \citep{Witt_2022}, in part to make comparisons easier. Simulated light curves were taken to have a mean observational cadence of 7 days (Figure~\ref{fig:lc-inference}). Real observations will not be consistent so shifts were added to each observation. These shifts were distributed normally with standard deviation of 1 day. The full observing baseline of LSST is expected to be 10 years with an annually recurring gap between observations. The length of these gaps will depend on sky location. A more optimistic baseline of 20 years was used for the ensemble analysis. Idealized versions of these light curves with no gaps were also studied to observe the effect that gaps had on parameter estimation.

Injections were done using our own code, adapted from the simulation routines in \texttt{EzTao} \citep{2022ascl.soft01001Y}. Analyses were then run over many iterations for a set of injections at the same values of the stochastic process, $\sigma=4$ mag and $\tau=175$ days.

\section{Results} \label{sec: results}

We use the KL method to estimate DRW parameters from simulated data to assess its accuracy. It is important to note that because the realizations of a GP are inherently stochastic, the maximum \textit{a posteriori} values are expected to be a spread centered around the true process values in parameter space.

\begin{figure}
    \centering
    \includegraphics[width=1\linewidth]{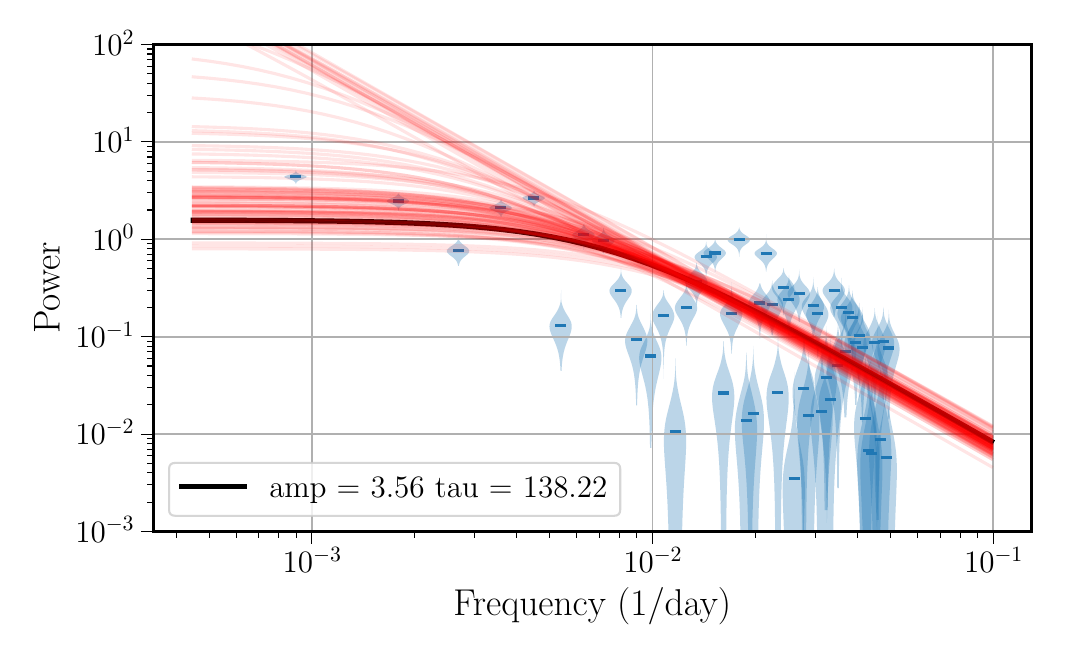}
    \caption{The BFS analysis of a DRW realization, along with the MAP continuous PSD. Power at each frequency is plotted as a violin. Samples from the posterior of amplitude and tau are drawn in red and can be seen to cluster around the MAP spectrum}
    \label{fig: ideal-freespec}
\end{figure}

\begin{figure}
    \centering
    \includegraphics[width=0.7\linewidth]{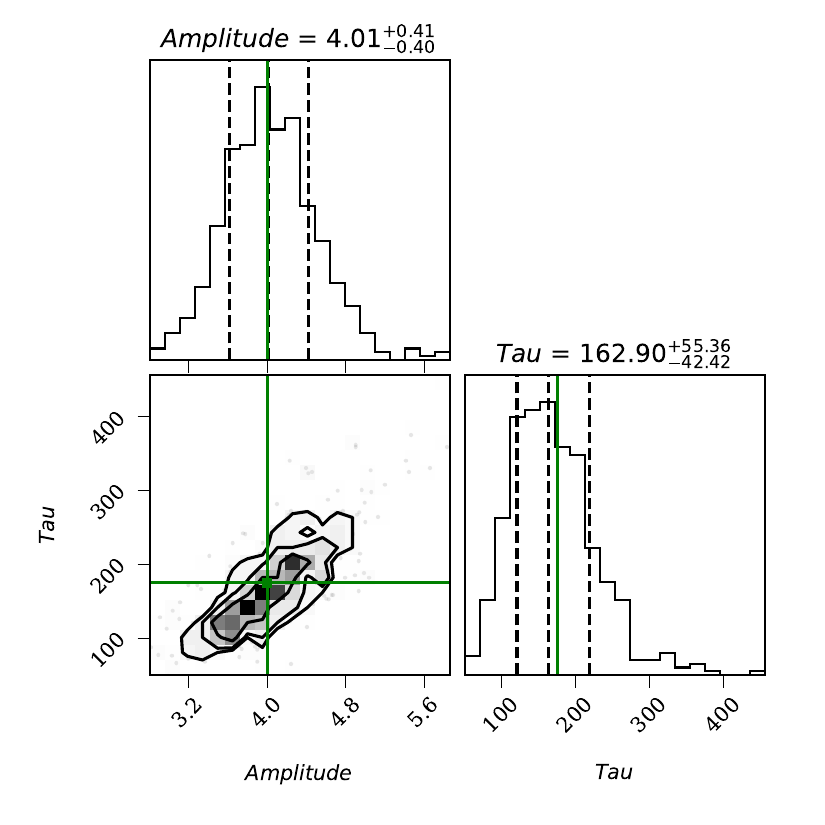}
    \caption{Maximum a posteriori distribution of 500 realizations.}
    \label{fig:MAP}
\end{figure}

\begin{figure}
    \centering
    \includegraphics[width=1\linewidth]{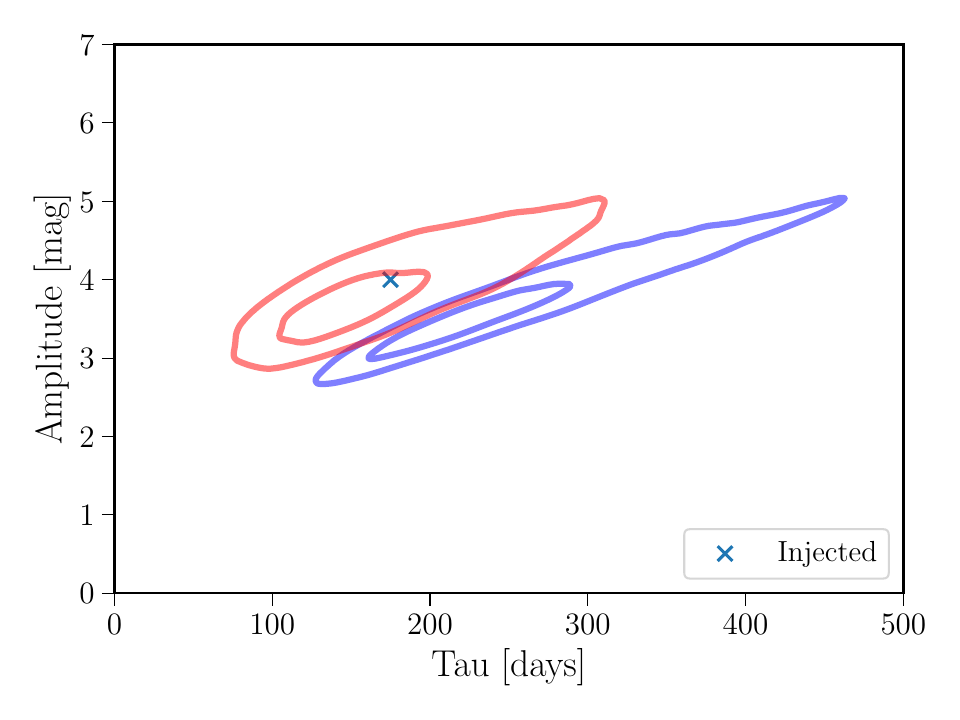}
    \caption{Posterior contours of a single idealized (no gaps) light curve. This realization was drawn from a process with known parameters, here marked as ``Injected''. The analysis was repeated in both the time and frequency domain, shown in blue and red respectively.}
    \label{fig: kl-posterior}
\end{figure}

\begin{figure}
    \centering
    \includegraphics[width=1\linewidth]{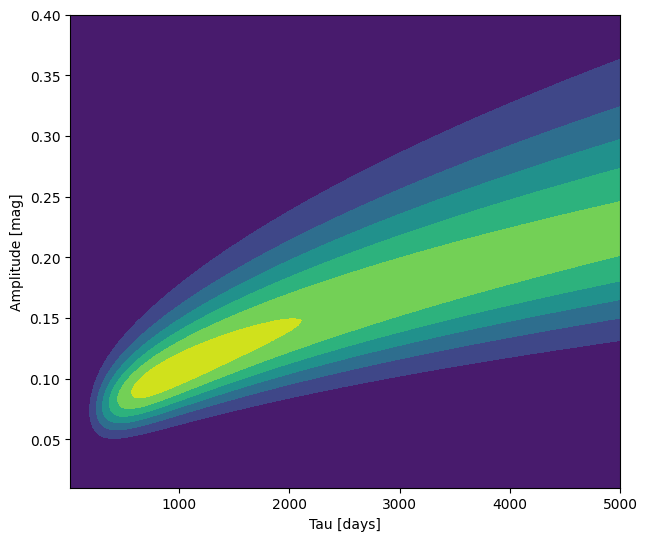}
    \caption{Posterior of PG 1302-102. Estimated values found in the literature are consistent with these results.}
    \label{fig: real}
\end{figure}

\begin{figure}
    \centering
    \includegraphics[width=1\linewidth]{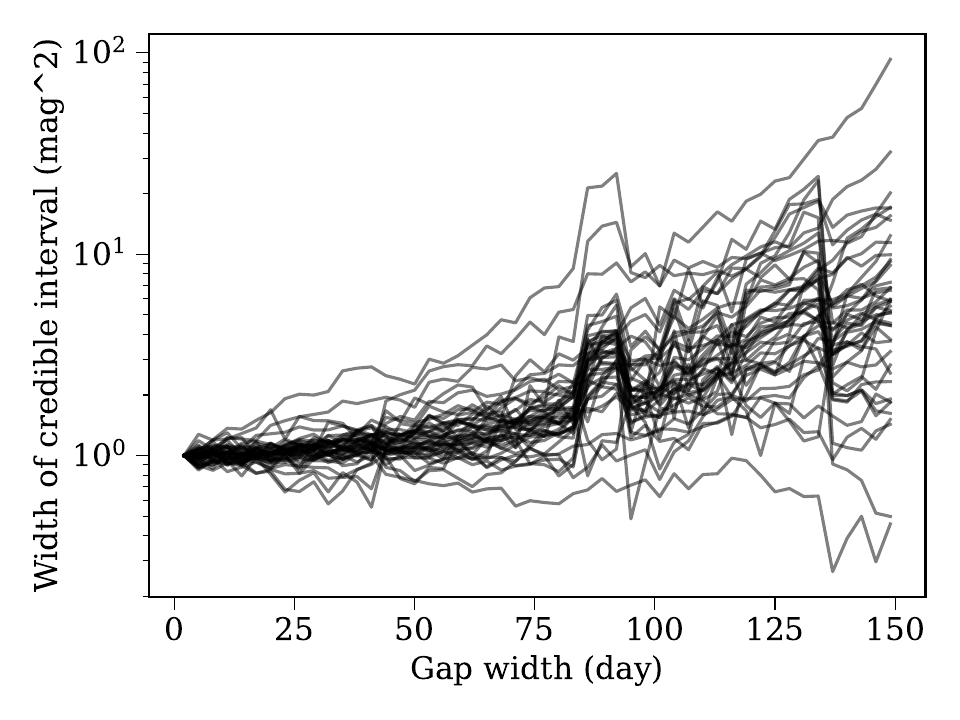}
    \caption{Relative change in width of spectrum posteriors as a function of gap width. Each line corresponds a frequency bin.}
    \label{fig: gap_effect}
\end{figure}

\begin{figure}
    \centering
    \includegraphics[width=1\linewidth]{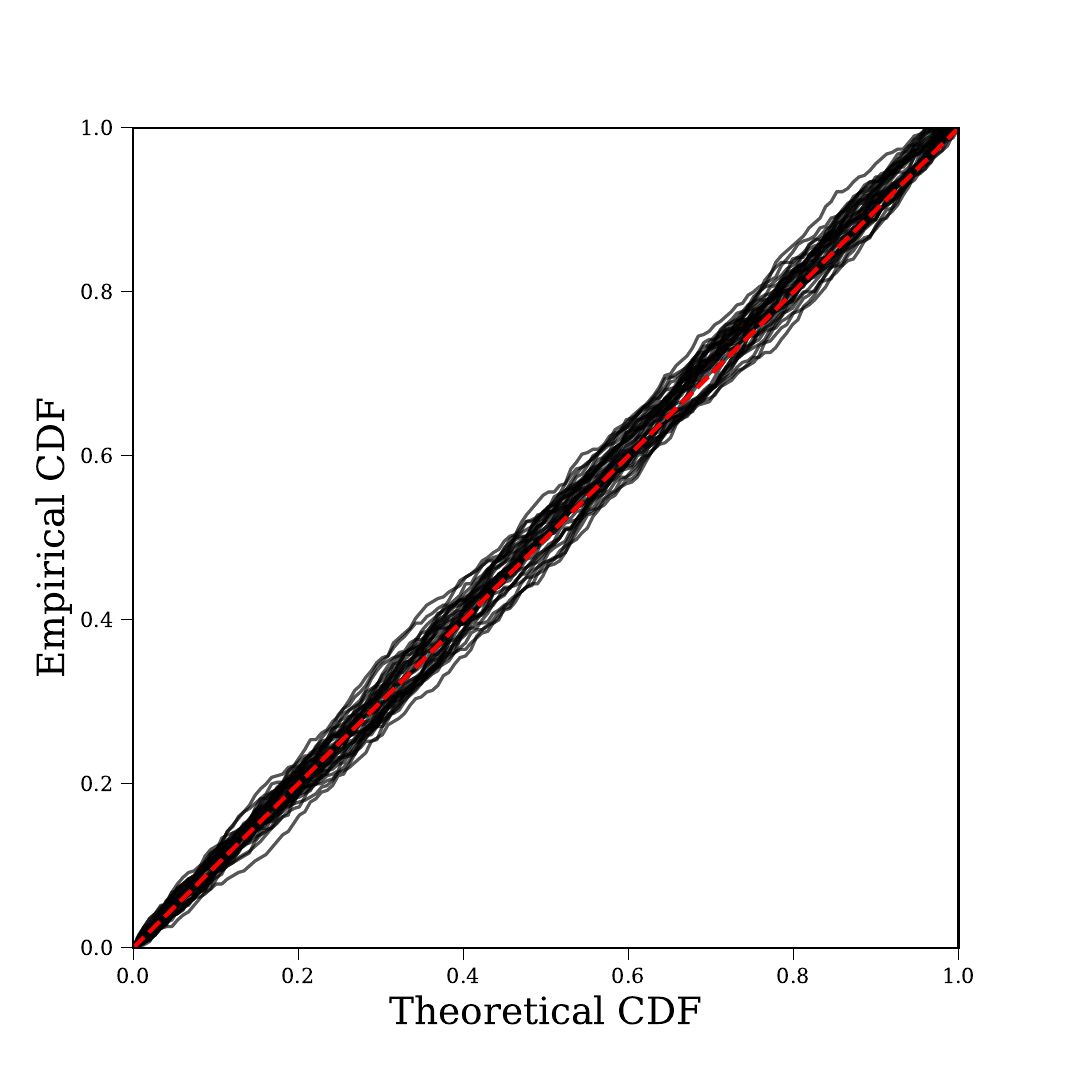}
    \caption{P-P plot of the p-values from 500 realizations of the same DRW process. Each line corresponds a frequency bin.}
    \label{fig: p-p_plot}
\end{figure}

\begin{figure}
    \centering
    \includegraphics[width=1\linewidth]{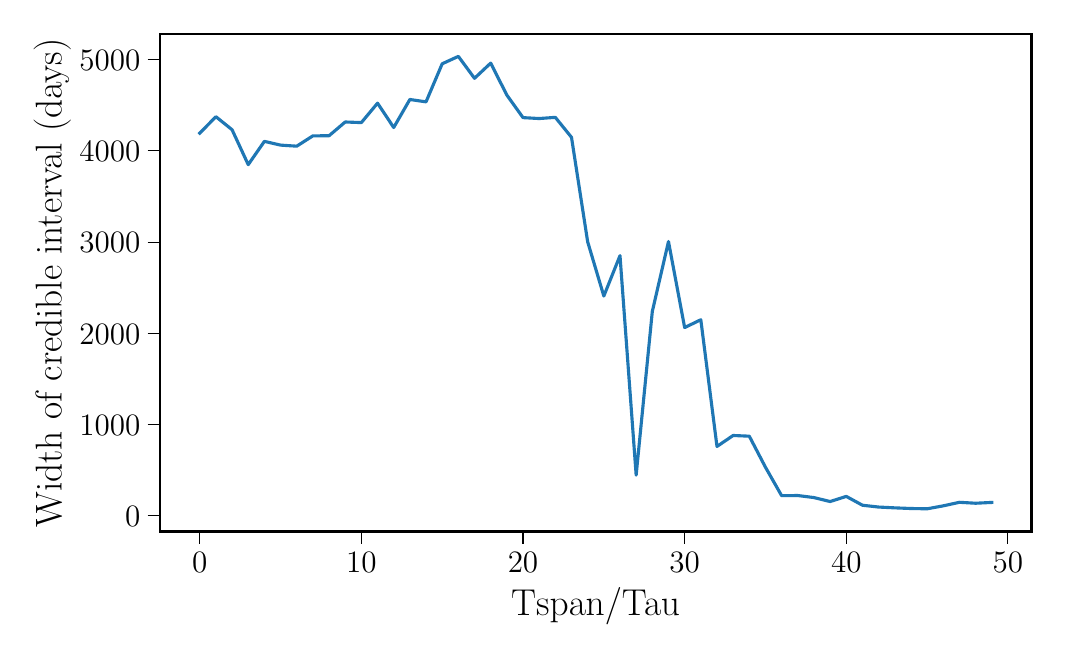}
    \caption{Width of the posterior on \(\tau\) as length of observation increases.}
    \label{fig: tau_stdev}
\end{figure}

\begin{figure}
    \centering
    \includegraphics[width=1\linewidth]{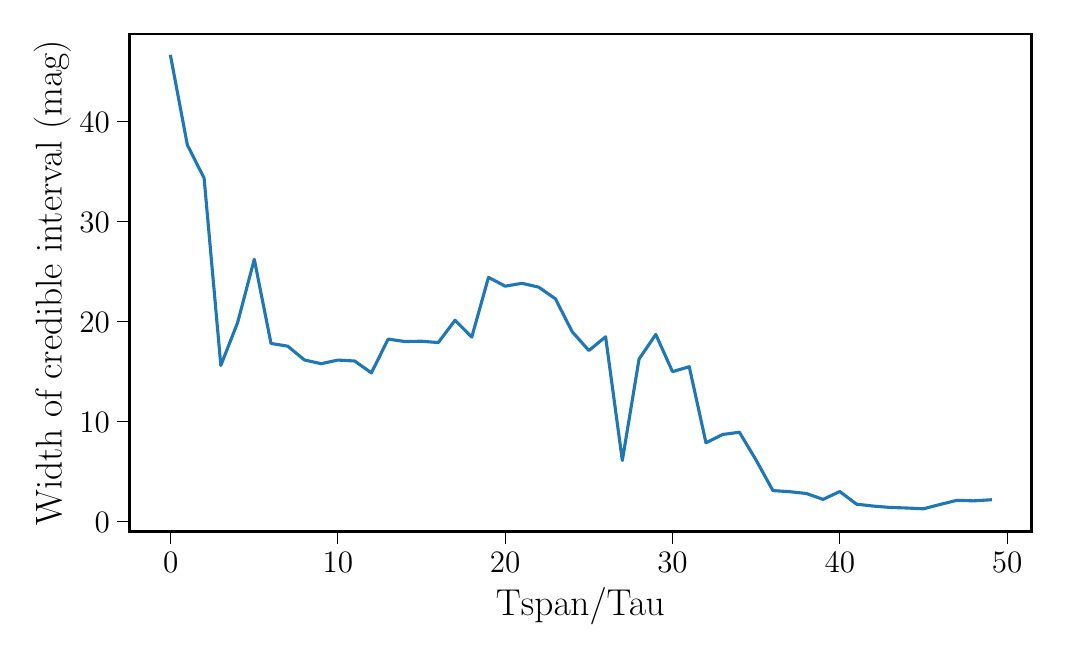}
    \caption{Width of the posterior on amplitude as length of observation increases.}
    \label{fig: amp_stdev}
\end{figure}

We find that both the amplitude and $\tau$ were recovered in regions of parameter space with accuracies consistent with the literature \citep{2010ApJ...708..927K,2017A&A...597A.128K}, see Figure~\ref{fig:MAP}. Processes with $\tau$ values comparable to either the observation baseline or cadence are poorly constrained. Within these bounds the parameter estimation is very accurate and limited by observation cadence and the number of frequency bins used in the BFS analysis. Introducing gaps effectively destroys the power spectral density information when the frequencies are assumed to be independent (Figure~\ref{fig: gap_effect}). This can be seen in Figure~\ref{fig:gap-inference}, where progressively larger seasonal observation gaps were introduced. The posterior on the power of each individual frequency broadens dramatically as the gap length increases (Figure~\ref{fig: ideal-freespec}). Despite this, when inter-frequency correlations are included the posterior of amplitude and $\tau$ broadens but remains fairly well constrained around the process values with only slight bias. Increasing the observation baseline relative to $\tau$ dramatically constrains the marginal posterior of $\tau$, much more than that of the amplitude. To see this a single simulated light curve was truncated at integer multiples of the injected $\tau$ and analyzed in the frequency domain, the number of Fourier terms where chosen dynamically to maximize the model evidence. The posterior variance was seen to be minimized when the observation baseline was roughly 40 times larger than $\tau$ (Figures~\ref{fig: tau_stdev} \& \ref{fig: amp_stdev}). While the posterior of a single realization is usually consistent with the parameters of the underlying process, many realizations, e.g., Figure~\ref{fig:MAP}, confirm that the ensemble distribution of maximum a posteriori (MAP) values is peaked at the correct process parameters. When the same ensemble of realizations was given seasonal gaps of around 4 months, the MAP distribution shown in Figure \ref{fig:MAP} slightly shift toward lower values of tau. This is consistent with what was found in \citet{Witt_2022} with time-domain analysis. An example of simulated data analyzed by both our Karhunen-Loeve frequency domain analysis and a standard time-domain analysis is included. The posteriors of each are displayed in Figures~\ref{fig: kl-posterior}. To further validate this method we took real light curve data for PG-1302-102 from the Catalina Sky Survey (CSS) and performed our frequency domain analysis \citep{2009ApJ...696..870D,Graham2015}.  Previous work in \citep{Vaughan_2010} has an estimate of $\tau$ = 550 days and amplitude = 0.11 mag, both with large uncertainties. The posterior in Figure \ref{fig: real} is equally unconstrained and has a MAP located at $\tau$ = 741 days and amplitude = 0.103. This shows our analysis method is consistent with others in the literature.

We also use the KL method to estimate the statistical significance of power in this simulated data. After the tests detailed above, we have well sampled Fourier coefficient posteriors of each simulated light curve. Each of these is a realization drawn from a single DRW process with known parameters. Given this knowledge we can calculate posterior predictive p-values for each analysis frequency in the manner described in section \ref{sec: p-values}, only now the posterior on the DRW parameters is effectively a Dirac delta function (as they are precisely known). This p-value calculation was repeated for all simulated light curves and their distribution was compared to a standard uniform; the expected distribution for p-values under the null hypothesis. In order to maximize the number of simultaneous tests, we used only the idealized non-gappy data. This preserves the statistical independence of each frequency bin and allows us to cleanly inspect the p-value distribution of each as its own random variable. We observe that the p-values across all frequency bins are uniformly distributed. Figure \ref{fig: p-p_plot} shows a P-P plot of the p-values for each frequency bin. This confirms our p-value calculation is a consistent statistic that behaves as expected.

\subsection{CRTS Binary Candidate Significance}

As a test on real data, we analyzed the 111 periodic quasar candidates of
\citet{Graham2015}, which were selected for periodicity in CRTS light curves
\citep{2009ApJ...696..870D} from a sample of about 243,500 spectroscopically
confirmed quasars. These light curves have baselines of roughly nine years. We were able to analyze 97 of the 111 candidates. For the remaining 14, the DRW fit returned parameters that are not physically meaningful for these light curves: either an amplitude $\sigma<0.002$~mag, or a timescale $\tau>8000$ days, which is more than twice the $\sim$9-year baseline and cannot be constrained by data of this length (Section~\ref{sec: results}). These objects were excluded on the basis of the DRW fit, not of their $p$-values.
For each object we ran the Bayesian Fourier analysis and DRW fit described
above and evaluated the KL posterior predictive $p$-value at the candidate period reported by \citet{Graham2015}. Here $p$ is the posterior-averaged probability that the fitted DRW noise process produces power at least as large as observed, so large values indicate no evidence of periodicity beyond noise. Posterior predictive $p$-values are conservative, concentrated away from zero under the null \citep{Meng_1994}.

\begin{figure}
    \centering
    \includegraphics[width=1\linewidth]{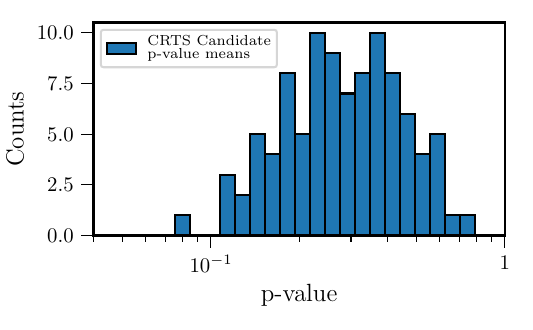}
    \caption{Distribution of KL $p$-values at the candidate periods for the
    97 of 111 periodic quasar candidates of \citet{Graham2015} analyzed. All are above 0.075.}
    \label{fig:crts-pvalues}
\end{figure}

Figure~\ref{fig:crts-pvalues} shows the distribution of these $p$-values. All analyzed candidates have $p>0.075$ (median $p=0.281$), so none is significant at any
conventional threshold: DRW noise alone accounts for the apparent periodicity
in every case.

Large p-values are expected here. DRW noise readily produces quasi-sinusoidal
variability on timescales comparable to the baseline, so the periodicity of a
red-noise light curve is often unremarkable \citep{Vaughan_2016}. We find no
evidence that these candidates differ from damped-random-walk noise, consistent with \citet{Foustoul_2025}, who extended the light curves of the
\citet{Graham2015} candidates with ZTF data and found that for 58 of the 89
with ZTF coverage the later variability no longer follows the CRTS modulation. These are single-period p-values at periods
fixed by \citet{Graham2015}. They do not account for the number of quasars
searched in selecting the candidates, so a correction for trials could only
make them less significant. A DHO, which describes quasar variability better
than a DRW \citep{2022ApJ...936..132Y,2025ApJ...992..130Y}, can place a
spectral peak near a candidate frequency and would likely give larger (less
significant) p-values still; we leave this to future work.

\section{Conclusions}\label{sec: conclusions}

We have presented a frequency-domain framework for analyzing Gaussian-process
variability using the Karhunen-Loeve (KL) expansion. The KL expansion has a long
history in cosmology, where it provides optimal orthogonal bases for galaxy
redshift surveys and large cosmological data sets
\citep{Vogeley_1996,Tegmark_1997}, but to our knowledge this is one of the first
applications to the stochastic variability of individual astrophysical sources.

The method has two stages. First, a Bayesian Fourier analysis converts an unevenly sampled, gappy light curve into a set of Fourier coefficients and their covariance matrix. This is a compact and efficient data product, and all downstream model analyses are performed on it rather than on the full time series. It is a spectral characterization of the AGN in its own right: it can be built from archival light curves from surveys such as CRTS and ZTF and updated as LSST and other surveys extend the baseline, and the same compressed data can be reused to test any stationary noise model without returning to the light curve. Applied to successive windows of a light curve, the same analysis yields a Bayesian spectrogram of the AGN, the time-resolved counterpart of the periodogram, in which the uncertainties and the correlations between frequencies induced by gaps are carried along rather than discarded. Because the posterior of the
coefficients is Gaussian with a closed form, each window requires only a small linear solve rather than a sampling run, so such spectrograms are inexpensive to compute, for a single object or across a survey. Second, the KL expansion gives the exact joint distribution of these
coefficients for a given stochastic process. Although closed-form eigenvalues and
eigenfunctions are not available for every model, the expansion applies to any
CARMA process, so the same machinery can be used to compare models within the
CARMA family, or any stochastic model with a well-defined power spectral density.

Because the KL representation gives the distribution of the power at each
frequency directly, it yields per-frequency $p$-values for periodic signals
without the costly simulation of large ensembles of light curves (e.g., $10^5$ simulated light curves per object in \citealt{Huijse_2026}). This is the
quantity needed to judge whether apparent periodicity in an AGN light curve, such
as a supermassive black hole binary candidate, is significant against intrinsic
red noise. Seasonal gaps broaden the posteriors and, once correlations between frequencies are included in the likelihood, bias them only slightly.
We recover DRW parameters accurately when the process timescale is well
inside the observing baseline and above the cadence, and we find these limits
where the parameters become poorly constrained.

These features give the frequency-domain approach practical advantages over
time-domain Gaussian-process methods, which estimate the power spectral shape
\citep{Lefkir_2025} or search for periodicities of arbitrary shape
\citep{Bertassi_2026} but must be refit to the light curve for each model.
Once the Fourier coefficients and their covariance are in hand, which for this
model takes a single linear solve costing of order a millisecond, each evaluation
of the KL likelihood depends only on the $2N_{freq}$-dimensional coefficient
Gaussian and not on the number of observations. Fitting an additional noise
model to a single object then takes of order seconds, regardless of the length
of the light curve. By comparison, a time-domain fit takes of order seconds when
the Gaussian-process likelihood is evaluated with an $O(N)$ solver, with a cost that grows both with the number of observations and,
for CARMA models, with the order of the process, and minutes to hours for a dense
implementation once a light curve has more than $\sim$$10^{3}$ points. The
one-time Fourier analysis therefore adds a negligible cost to a
model comparison. Significance estimates differ more
sharply: the KL framework yields per-frequency $p$-values in seconds, whereas
estimating them from simulated light curves, as in the time-domain approach, takes of
order tens of minutes to hours per object, for $\sim$$10^{5}$ realizations. The correlations between frequencies induced by gaps and
uneven sampling are also captured explicitly in the coefficient covariance, which
makes the effect of the sampling on the spectral information directly visible.

The same formalism extends naturally to other stochastic processes, for example in pulsar timing and gravitational-wave noise modeling, and to richer CARMA models such as the damped harmonic oscillator \citep{2022ApJ...936..132Y,2025ApJ...992..130Y}, which we leave for future work.
Combined with fast multiband CARMA tools for LSST, such as \texttt{EzTaoX} \citep{2026ApJ...998..144Y,EzTaoX_2026}, this opens the way to significance tests for periodicity in multiband survey data.

\section*{Software}

\texttt{JAX} \citep{jax2018github}, \texttt{NumPyro} \citep{2019arXiv191211554P,Bingham_2019}, \texttt{ANGST}, \texttt{matplotlib} \citep{Hunter_2007}, \texttt{NumPy} \citep{Harris_2020}

\section*{Acknowledgements}
The authors would like to thank Alexander W. Criswell for comments on an early draft of this work. They also acknowledge support from NSF CAREER Award No.~2339728 and NSF Physics Frontiers Center award No.~2020265 and No.~2607948. DW acknowledges support from a Royal Society University Research Fellowship (URF-R1-251896).

\newpage
\appendix
 
\section{Projection onto other frequencies} \label{sec:proj-freq}

Defining the non-unitary Fourier transform as
\begin{align*}
    \mathcal{F}
                \Bigl[
                    f(t)
                \Bigr]
    &= \int_{-\infty}^{\infty} f(t)
        e^{-i\omega t} \,dt ,
\end{align*} 
a general single frequency sinusoidal signal can be written as $s(t)= a \cos(\omega_0 t) + b \sin(\omega_0 t)$. Its Fourier transform is then
\small
\begin{align*}
    \mathcal{F}\Bigl[
                    s(t)
                \Bigr]
    &= \int_{-\infty}^{\infty} 
                            \Bigl(
                            a \cos(\omega_0 t) + b \sin(\omega_0 t)
                            \Bigr)
        e^{-i\omega t} \,dt
    \\\
    &=  a \int_{-\infty}^{\infty} \cos(\omega_0 t) e^{-i\omega t} \,dt
        +
        b \int_{-\infty}^{\infty} \sin(\omega_0 t) e^{-i\omega t} \,dt
    \\\
    &=  a \pi \Big[
            \delta(\omega - \omega_0) + \delta(\omega + \omega_0)
            \Big]
    \ -\ ib \pi \Big[
            \delta(\omega - \omega_0) - \delta(\omega + \omega_0)
            \Big]
    \\
    &=  \pi\Bigl(
            a-ib 
        \Bigl)
        \delta(\omega - \omega_0)
        +
        \pi\Bigl(
            a+ib
        \Bigr)
        \delta(\omega + \omega_0)
    \\
    &= S(\omega).
\end{align*} 
\normalsize

The window function \(w(t)\) has a value of 1 within the region \(0 \le t \le T \) and zero everywhere else. This can be expressed as the difference of two Heaviside Step Functions, $w(t)= H(t) - H(t-T)$ and, when multiplied with our signal \(s(t)\), limits it to the finite observation time span \(T\). The Fourier transform of $w(t)$ is well known,
\begin{align*}
    \mathcal{F}\Bigl[
                    w(t)
                \Bigr]
    &= i \frac{ 1 - \cos(\omega T) }{\omega}
        +
        \frac{
            \sin(\omega T)
            }{\omega }
    \\\
    &= W(\omega).
\end{align*} 
We can use the Convolution Theorem to evaluate the Fourier transform for a finite chunk of an arbitrary sinusoidal signal 
\begin{align*}
    \mathcal{F}\Bigl[
                    s(t) w(t)
                \Bigr]
    &= \mathcal{F}\Bigl[
                    s(t)
                \Bigr]
                *
        \mathcal{F}\Bigl[
                    w(t)
                \Bigr]
    \\
    &= S(\omega) * W(\omega),
\end{align*}
where the convolution is defined as
\begin{align*}
    S(\omega) * W(\omega)
    &= \frac{1}{2\pi}\int_{-\infty}^{\infty} S(\omega - s)W(s) \,ds.
\end{align*} 
The Dirac delta function makes the evaluation of this integral is trivial, giving,
\begin{align*}
    S(\omega) * W(\omega)
    =& (a-ib)  \int_{-\infty}^{\infty}\! \!\delta(\omega - \omega_0 -s) W(s)\,dt
         + (a+ib)  \int_{-\infty}^{\infty} \!\!\delta(\omega + \omega_0 -s) W(s)\,dt\\
    =& \frac{1}{2}(a-ib)\Biggl(
                i\frac{ 1 - \cos \Bigl((\omega - \omega_0) T\Bigr) }{(\omega - \omega_0)}+\frac{\sin\Bigl((\omega - \omega_0) T\Bigr)}{(\omega - \omega_0)}
            \Biggr)\\
    &+  \frac{1}{2}(a+ib)  \Biggl(
                            i\frac{ 1 - \cos \Bigl((\omega + \omega_0) T\Bigr) }{(\omega + \omega_0)}+\frac{\sin \Bigl((\omega + \omega_0) T\Bigr)}{(\omega + \omega_0)}
                            \Biggr) 
\end{align*} 
This result can be used to write a projection function with purely real component and purely imaginary components, $P_{\omega_0 a b}(\omega) = R_{\omega_0 a b}(w) + iI_{\omega_0 a b}(w)$.
These functions give the projection of a sinusoidal signal with coefficients \((a, b)\) at frequency \(\omega_0\) which was observed for time \(T\) onto all other frequencies. 
\begin{align*}
    s(t) 
    =& \frac{1}{2}R_{\omega_0 a b}(0) \  + \  \sum_{n=1}^{\infty} R_{\omega_0 a b}\Bigl(\frac{2\pi n}{T}\Bigr) \cos \Bigl(\frac{2\pi n }{T}t\Bigr)  
    \  + \  \sum_{n=1}^{\infty}I_{\omega_0 a b}\Bigl(\frac{2\pi n}{T}\Bigr) \sin \Bigl(\frac{2\pi n}{T}t\Bigr).
\end{align*}
One should note that arriving at the above expression necessitates the inclusion of the negative frequencies contributions, as well as an additional factor of $\frac{1}{T}$.
\begin{align*}
    R_{\omega_0 a b}(w) 
    &= a\Biggl(
            \frac{\sin\Bigl((\omega - \omega_0)T \Bigr)}{(\omega - \omega_0) T}
            +
            \frac{\sin\Bigl((\omega + \omega_0)T \Bigr)}{(\omega + \omega_0) T}
        \Biggr)
          + b  \Biggl(-
                \frac{ 1 - \cos \Bigl((\omega - \omega_0) T\Bigr) }{(\omega - \omega_0) T}
                +
                \frac{ 1 - \cos \Bigl((\omega + \omega_0) T\Bigr) }{(\omega + \omega_0) T}
                \Biggr)\\
    I_{\omega_0 a b}(w) &= 
       a\Biggl(
                \frac{ 1 - \cos \Bigl((\omega - \omega_0) T\Bigr) }{(\omega - \omega_0) T}
                +
                \frac{ 1 - \cos \Bigl((\omega + \omega_0) T\Bigr) }{(\omega + \omega_0) T}
            \Biggr)
          + b\Biggl(
                \frac{\sin\Bigl((\omega - \omega_0)T \Bigr)}{(\omega - \omega_0) T}
                -
                \frac{\sin\Bigl((\omega + \omega_0)T \Bigr)}{(\omega + \omega_0) T}
            \Biggr)
\end{align*} 
The broad and continuous nature of this result stems from the finite width of the windowing function and its sharp cutoff at the edges. This phenomena is sometimes referred to as \emph{spectral leakage}. If one performs a Fourier series expansion of the windowed signal over the domain \(t\in \left[0,\,T\right]\), the coefficients will then be the real and imaginary components of the projection function evaluated at integer multiples of \(\tfrac{2\pi}{T}\),

If \(s(t)\) is instead a sum of \(K\) sinusoidal functions (each with their own frequencies and coefficients) the Fourier series expansion is then simply the double sum 
\begin{align*}
    s(t) 
    &= \sum_{i=1}^{K}\frac{1}{2}R_{i}(0) \ + \ \sum_{n=1}^{\infty} \sum_{i=1}^{K}R_{i}\Bigl(\frac{2\pi n}{T}\Bigr) \cos \Bigl(\frac{2\pi n}{T}t\Bigr)
    \ +\
     \sum_{n=1}^{\infty}\sum_{i=1}^{K}I_{i}\Bigl(\frac{2\pi n}{T}\Bigr) \sin \Bigl(\frac{2\pi n}{T}t\Bigr),
\end{align*}
where we have dropped the \(\omega_i,\, a_i,\,b_i\) subscripts on the Projection function components since they are implicit in the index \(i\).

\section{Products and quotients of Gaussian distributions} \label{sec:combined-gauss}

The following results were adapted from incomplete expressions found in \citep{HernandezLobato_2010}.

\vspace{10pt}

Product of two D-dimensional Gaussian distributions:

\begin{align*}
& & V_3&=(V_1^{-1} \ + \ V_2^{-1})^{-1} \\
&N(\vec{m}_1 , \ V_1) N(\vec{m}_2 , \ V_2) =  a_0N(\vec{m}_3 , \ V_3) & \vec{m}_3 &=  V_3(V_1^{-1}\vec{m}_1 \ + \ V_2^{-1}\vec{m}_2) \\
& & a_0&=\sqrt{\frac{|V_3|}{(2\pi)^{D}|V_1||V_2|}} e^{-\frac{1}{2} (\vec{m}_1^{T} V_1^{-1} \vec{m}_1 \ + \ \vec{m}_2^{T} V_2^{-1} \vec{m}_2  \ - \ \vec{m}_3^{T} V_3^{-1} \vec{m}_3)}
\end{align*}

\vspace{10pt}

Quotient of two D-dimensional Gaussian distributions:

\begin{align*}
& & V_3&=  (V_1^{-1} \ - \ V_2^{-1})^{-1} \\
&\frac{N(\vec{m}_1 , \ V_1)} {N(\vec{m}_2 , \ V_2)} =  b_0N(\vec{m}_3 , \ V_3) 
 & \vec{m}_3&=  V_3(V_1^{-1}\vec{m}_1 \ - \ V_2^{-1}\vec{m}_2) \\
& & b_0&=  \sqrt{\frac{(2\pi)^{D}|V_3||V_2|}{|V_1|}} e^{-\frac{1}{2} (\vec{m}_1^{T} V_1^{-1} \vec{m}_1 \ - \ \vec{m}_2^{T} V_2^{-1} \vec{m}_2  \ - \ \vec{m}_3^{T} V_3^{-1} \vec{m}_3)}
\end{align*}

\vspace{10pt}

Quotient of the product of two D-dimensional Gaussian distributions:

\begin{align*}
& & V_4&=  (V_1^{-1} \ + \ V_2^{-1} \ - \ V_3^{-1})^{-1} \\
&\frac{N(\vec{m}_1 , \ V_1) N(\vec{m}_2 , \ V_2) } {N(\vec{m}_3 , \ V_3)}=  z_0N(\vec{m}_4 , \ V_4) 
 & \vec{m}_4&=  V_4(V_1^{-1}\vec{m}_1 \ + \ V_2^{-1}\vec{m}_2 \ - \ V_3^{-1}\vec{m}_3) \\
& & z_0&=  \sqrt{\frac{|V_4||V_3|}{|V_1||V_2|}} e^{-\frac{1}{2} (\vec{m}_1^{T} V_1^{-1} \vec{m}_1 \ + \ \vec{m}_2^{T} V_2^{-1} \vec{m}_2 \ - \ \vec{m}_3^{T} V_3^{-1} \vec{m}_3  \ - \ \vec{m}_4^{T} V_4^{-1} \vec{m}_4)}
\end{align*}

\vspace{10pt}

In the derivation of this method's likelihood function we encountered Equation~\eqref{eq: 57} which has a quotient of the product of two multivariate Gaussian distributions within an integral. Using the results above we can find the equivalent scaled Gaussian distribution.

\begin{align*}
& & V&=  (A^{-1} \ + \ \Phi^{-1} \ - \ S^{-1})^{-1} \\
&\frac{N(\vec{\mu} , \ A) N(0 , \ \Phi) } {N(0 , \ S)} =  z_0N(\vec{m} , \ V) 
 & \vec{m}&= VA^{-1}\vec{\mu} \\
& & z_0&=  \sqrt{\frac{|S|}{|A^{-1} \ +  \ \Phi^{-1} \ - \ S^{-1}||A||\Phi|}} e^{\frac{1}{2} \vec{\mu}^{T}
    \big( A^{-1}(A^{-1} \ + \ \Phi^{-1} \ - \ S^{-1})^{-1}A^{-1} \ - \ A^{-1}\big)\vec{\mu}}
\end{align*}

\vspace{30pt}

\section{Fourier Model Evidence} \label{sec:fourier-z}

To calculate the probability of the data \(\vec{x}\) given any and all possible Fourier coefficients we must evaluate the following integral.
\begin{align}
    P_{\vec{a}}\left(\vec{x}\right) 
    &= \int_{-\infty}^{\infty} P(\vec{x}\mid\vec{a})
        P(\vec{a}) \,d\vec{a}.
\end{align}
Both \(P(\vec{x}\mid\vec{a})\) and \(P(\vec{a})\) are multivariate gaussian distributions of dimensions \(N_t\) and \(2N_{freq}\) respectively.

\begin{align}
P(x \vert \vec{a}) 
    &=  \frac{1}{\sqrt{(2\pi)^{N_t}|\Sigma|}} e^{-\frac{1}{2} (\vec{x} - \vec{f})^{T} \Sigma^{-1} (\vec{x} - \vec{f})} & P(\vec{a})= \frac{1}{\sqrt{(2\pi)^{2N_{freq}}|S|}} e^{-\frac{1}{2} \vec{a}^{T} S^{-1} \vec{a}}
\end{align}

To make the dependence of \(P(\vec{x}\mid\vec{a})\) on the BFS model's Fourier coefficients explicit, we write \(\vec{f}\) as the projection of \(\vec{a}\) onto the time domain via the (\(N_t \times 2 N_{freq}\)) matrix \(F\), $\vec{f} = F\vec{a}$. 

\begin{align*}
 && (\vec{x} - \vec{f})^{T} \Sigma^{-1} (\vec{x} - \vec{f})
 &=  (\vec{x} - F\vec{a} )^{T} \Sigma^{-1} (\vec{x} - F\vec{a} )    \\
    &&&= (\vec{x}^T - \vec{a}^TF^T)\Sigma^{-1} (\vec{x} - F\vec{a} )
    \\
    &&&= (\vec{x}^T\Sigma^{-1} - \vec{a}^TF^T\Sigma^{-1}) (\vec{x} - F\vec{a} )
    \\
    &&&= \vec{x}^T\Sigma^{-1}(\vec{x} - F\vec{a} ) - \vec{a}^TF^T\Sigma^{-1} (\vec{x} - F\vec{a} )
    \\
    &&&= \vec{x}^T\Sigma^{-1}\vec{x} - \vec{x}^T\Sigma^{-1}F\vec{a} - \vec{a}^TF^T\Sigma^{-1}\vec{x} + \vec{a}^TF^T\Sigma^{-1}F \vec{a}
    \\
    &&&= \vec{x}^T\Sigma^{-1}\vec{x} + \vec{a}^TF^T\Sigma^{-1}F \vec{a} - 2\vec{x}^T\Sigma^{-1}F\vec{a}
\end{align*}

\begin{align*}
P(\vec{x} \vert\vec{a}) 
    &=  \frac{1}{\sqrt{(2\pi)^{N_t}|\Sigma|}} e^{-\frac{1}{2}\vec{x}^T\Sigma^{-1}\vec{x}} \ \ e^{-\frac{1}{2}\vec{a}^TF^T\Sigma^{-1}F \vec{a}}  \ \ e^{ \vec{x}^T\Sigma^{-1}F\vec{a}}
\end{align*}

We can plug this back into the integral and simplify,
\begin{align*}
    P_{\vec{a}}(\vec{x}) &=  \frac{1}{\sqrt{(2\pi)^{N_t}(2\pi)^{2N_{freq}}|\Sigma||S|}}\int_{-\infty}^{\infty} \Bigg[e^{-\frac{1}{2}\vec{x}^T\Sigma^{-1}\vec{x}} \ \ e^{-\frac{1}{2}\vec{a}^TF^T\Sigma^{-1}F \vec{a}}  \ \ e^{ \vec{x}^T\Sigma^{-1}F\vec{a}} \Bigg] \Bigg[ e^{-\frac{1}{2} \vec{a}^{T} S^{-1} \vec{a}} \Bigg] \ d\vec{a}
    \\
    &=  \frac{e^{-\frac{1}{2}\vec{x}^T\Sigma^{-1}\vec{x}}}{\sqrt{(2\pi)^{N_t}(2\pi)^{2N_{freq}}|\Sigma||S|}}\int_{-\infty}^{\infty} \Bigg[ \ \ e^{-\frac{1}{2}\vec{a}^TF^T\Sigma^{-1}F \vec{a}}  e^{-\frac{1}{2} \vec{a}^{T} S^{-1} \vec{a}}\ \  \Bigg] \Bigg[  e^{\vec{x}^T\Sigma^{-1}F\vec{a}}\Bigg] \ d\vec{a}
    \\
    &=  \frac{e^{-\frac{1}{2}\vec{x}^T\Sigma^{-1}\vec{x}}}{\sqrt{(2\pi)^{N_t}(2\pi)^{2N_{freq}}|\Sigma||S|}}\int_{-\infty}^{\infty} \Bigg[ \ \ e^{-\frac{1}{2}\vec{a}^T(F^T\Sigma^{-1}F + S^{-1})\vec{a}}  \ \  \Bigg] \Bigg[  e^{ \vec{x}^T\Sigma^{-1}F\vec{a}}\Bigg] \ d\vec{a}.
\end{align*}
Renaming variables to de-clutter, we see the exponent within the integral contains a linear and quadratic term in \(\vec{a}\).

\begin{align*}
G &= F^T\Sigma^{-1}F + S^{-1} &
    P_{\vec{a}}(\vec{x}) &=  \frac{e^{-\frac{1}{2}\vec{x}^T\Sigma^{-1}\vec{x}}}{\sqrt{(2\pi)^{N_t}(2\pi)^{2N_{freq}}|\Sigma||S|}}\int_{-\infty}^{\infty}  \ \ e^{-\frac{1}{2}\vec{a}^TG\vec{a} \ + \ \vec{x}^T\Sigma^{-1}F\vec{a}} \ d\vec{a}.
\end{align*}
Completing the square in this exponent also gives the posterior of the coefficients. Writing
\begin{align*}
    -\tfrac{1}{2}\vec{a}^TG\vec{a} + \vec{x}^T\Sigma^{-1}F\vec{a}
    &= -\tfrac{1}{2}(\vec{a}-\vec{\mu})^TG(\vec{a}-\vec{\mu}) + \tfrac{1}{2}\vec{\mu}^TG\vec{\mu},
    & \vec{\mu} &= G^{-1}F^T\Sigma^{-1}\vec{x},
\end{align*}
the dependence on $\vec{a}$ is exactly that of a multivariate normal distribution, so
\begin{align*}
    P(\vec{a}\mid\vec{x}) = N(\vec{\mu},\,\mathbf{A}), \qquad
    \mathbf{A} = G^{-1} = \left(F^T\Sigma^{-1}F + S^{-1}\right)^{-1}, \qquad
    \vec{\mu} = \mathbf{A}\,F^T\Sigma^{-1}\vec{x}.
\end{align*}
This is the mean and covariance that appear in Equation~\eqref{eq: 58}. It requires only a single solve of dimension $2N_{freq}$. Integrating over $\vec{a}$ the remaining factor $e^{\frac{1}{2}\vec{\mu}^TG\vec{\mu}}$ reproduces the evidence derived below.
By diagonalizing \(G\) we can rewrite the integral in terms of new uncorrelated variables \(\vec{u}\).
\begin{align*}
    G &= PQP^{-1} & 
    \\
    \vec{u} &= P^{-1}\vec{a} & \vec{a}^TG\vec{a} \ + \ \vec{x}^T\Sigma^{-1}F\vec{a}
    &=  \ \vec{u}^TQ\vec{u} \ + \ \vec{q}^T \vec{u} 
    \\
    \vec{q}^T &= \vec{x}^T\Sigma^{-1}FP &
\end{align*}
The new diagonal covariance matrix \(Q\) allows us to write the multivariate distribution as the product of 1-D distributions,
\begin{align*}
    P_{\vec{a}}(\vec{x}) &=  \frac{e^{-\frac{1}{2}\vec{x}^T\Sigma^{-1}\vec{x}}}{\sqrt{(2\pi)^{N_t}(2\pi)^{2N_{freq}}|\Sigma||S|}}\int_{-\infty}^{\infty}  \ e^{-\frac{1}{2} \vec{u}^TQ\vec{u} \ + \ \vec{q} \cdot \vec{u}} \ d\vec{u}
    \\
    &=  \frac{e^{-\frac{1}{2}\vec{x}^T\Sigma^{-1}\vec{x}}}{\sqrt{(2\pi)^{N_t}(2\pi)^{2N_{freq}}|\Sigma||S|}} \prod_{i}^{2N_{freq}} \int_{-\infty}^{\infty}  \ e^{-\frac{1}{2} \lambda_i u^2_i \ + \ q_i u_i} \ du_i,
\end{align*}
where \(\lambda_i\) is the $i$-th diagonal element of \(Q\) and \(q_i\) is the $i$-th component of \(\vec{q}\). Each 1-D integral can now be solved independently. This particular expression can be solved by ''completing the square`` in the Gaussian integral.

\begin{align*}
   \int_{-\infty}^{\infty}  \ \ e^{-ax^2 + bx} \ dx &= \sqrt{\frac{\pi}{a}}e^{\frac{b^2}{4a}} & P_{\vec{a}}(\vec{x}) &=  \frac{e^{-\frac{1}{2}\vec{x}^T\Sigma^{-1}\vec{x}}}{\sqrt{(2\pi)^{N_t}(2\pi)^{2N_{freq}}|\Sigma||S|}} \prod_{i}^{2N_{freq}} \sqrt{\frac{2\pi}{\lambda_i}}e^{\frac{q_i^2}{2\lambda_i}}
    \\
    &&&=  \frac{e^{-\frac{1}{2}\vec{x}^T\Sigma^{-1}\vec{x}}}{\sqrt{(2\pi)^{N_t}(2\pi)^{2N_{freq}}|\Sigma||S|}} \sqrt{\frac{(2\pi)^{2N_{freq}}}{|Q|}} \prod_{i}^{2N_{freq}} e^{\frac{q_i^2}{2\lambda_i}}
    \\
    &&&=  \frac{e^{-\frac{1}{2}\vec{x}^T\Sigma^{-1}\vec{x}}}{\sqrt{(2\pi)^{N_t}(2\pi)^{2N_{freq}}|\Sigma||S|}} \sqrt{\frac{(2\pi)^{2N_{freq}}}{|Q|}}  e^{\sum_{i}^{2N_{freq}}\frac{q_i^2}{2\lambda_i}}
    \\
    &&&=  \frac{e^{-\frac{1}{2}\vec{x}^T\Sigma^{-1}\vec{x}}}{\sqrt{(2\pi)^{N_t}(2\pi)^{2N_{freq}}|\Sigma||S|}} \sqrt{\frac{(2\pi)^{2N_{freq}}}{|Q|}}  e^{\frac{1}{2}\vec{q}^T Q^{-1}\vec{q}}
    \\
    &&&=  \frac{e^{-\frac{1}{2}\vec{x}^T\Sigma^{-1}\vec{x}}}{\sqrt{(2\pi)^{N_t}|\Sigma||S||G|}} e^{\frac{1}{2}\vec{q}^T Q^{-1}\vec{q}}
\end{align*}

Expanding back out to be in terms of the original variables we obtain a larger expression.

\begin{align*}
    P_{\vec{a}}(\vec{x}) =  \frac{1}{\sqrt{(2\pi)^{N_t}|\Sigma||S||F^T\Sigma^{-1}F + S^{-1}|}} e^{\frac{1}{2}\vec{x}^T\bigg(\Sigma^{-1}F(F^T\Sigma^{-1}F + S^{-1})^{-1}F^T\Sigma^{-1} \ - \ \Sigma^{-1}\bigg)\vec{x}}
\end{align*}

\section{Limiting Cases of Power Distribution} \label{sec:power-lim}

The distribution of the power $\rho^2$ at each frequency bin for a generic GP has been shown to have the following form.

\begin{align*}
    P(\rho^2) = \frac{1}{2\sigma_1\sigma_2} \exp{\left(-\frac{\sigma_1^2 + \sigma_2^2}{4\sigma_1^2\sigma_2^2}\rho^2\right)}\ I_0 \left(\frac{\sigma_2^2-\sigma_1^2}{4\sigma_1^2\sigma_2^2}\rho^2\right)
\end{align*}
Where \(\sigma_1^2\) and \(\sigma_2^2\) are the variances of the independent coefficients, i.e., the eigenvalues of the diagonalized coefficient
covariance matrix. Since $I_0$ is even, the order of $\sigma_1^2$ and $\sigma_2^2$ in its argument does not matter. Below are calculations which show it reduces to the correct expressions in the limit of two simplifying assumptions.

\subsection*{Case 1 : \(\sigma_2^2 \rightarrow 0\)}

Looking at the argument of \(I_0\) we see it approaches infinity. For large arguments this function has a simpler asymptotic form.

\begin{align*}
     \frac{\sigma_1^2-\sigma_2^2}{4\sigma_1^2\sigma_2^2}\rho^2 &\rightarrow \infty
&
     I_0 \left(z\right) &\approx \frac{1}{\sqrt{2\pi z}}e^{z}
\end{align*}

\begin{align*}
    P(\rho^2) &\approx \frac{1}{2\sigma_1\sigma_2}
    \exp{\left(-\frac{\sigma_1^2 + \sigma_2^2}{4\sigma_1^2\sigma_2^2}\rho^2\right)}\
    \frac{1}{\sqrt{2\pi \frac{\sigma_1^2-\sigma_2^2}{4\sigma_1^2\sigma_2^2}\rho^2}}
    \exp{\left(\frac{\sigma_1^2-\sigma_2^2}{4\sigma_1^2\sigma_2^2}\rho^2\right)}
    \\
    &\approx
    \frac{1}{\sqrt{2\pi  \left(\sigma_1^2-\sigma_2^2\right)\rho^2}}
    \exp{\left(-\frac{\sigma_1^2 + \sigma_2^2}{4\sigma_1^2\sigma_2^2}\rho^2\right)}\
    \exp{\left(\frac{\sigma_1^2-\sigma_2^2}{4\sigma_1^2\sigma_2^2}\rho^2\right)}
    \\
    &\approx
    \frac{1}{\sqrt{2\pi  \left(\sigma_1^2-\sigma_2^2\right)\rho^2}}
    \exp{\left(-\frac{2\sigma_2^2}{4\sigma_1^2\sigma_2^2}\rho^2\right)}
    \\
    &\approx
    \frac{1}{\sqrt{2\pi  \left(\sigma_1^2-\sigma_2^2\right)\rho^2}}
    \exp{\left(-\frac{\rho^2}{2\sigma_1^2}\right)}
\end{align*}

Provided \(\sigma_1^2 \) is not identically zero, \(\sigma_1^2 \gg \sigma_2^2\),
\begin{align*}
    P(\rho^2) \approx
    \frac{1}{\sqrt{2\pi  \sigma_1^2\rho^2}}
    \exp{\left(-\frac{\rho^2}{2\sigma_1^2}\right)}.
\end{align*}
Which is a scaled \(\chi^2\) distribution with 1 degree of freedom. By setting \(\sigma_1^2 = 1\) we see it reduces to a standard \(\chi^2\) distribution with 1 degree of freedom. This is exactly what one would expect, as we have essentially flattened a 2-D Gaussian into a 1-D Gaussian.

\subsection{Case 2 : \(\sigma_2^2 \rightarrow \sigma_1^2\)}

The distribution of power can be rewritten in terms of the ratio between \(\sigma_2^2 \) and \(\sigma_1^2\).
\begin{align*}
    r &= \frac{\sigma_2^2}{\sigma_1^2} &
    P(\rho^2) &= \frac{1}{2\sigma_1^2\sqrt{r}} \exp{\left[-\frac{\rho^2}{4\sigma_1^2}\left(\frac{1}{r}+1\right)\right]}\ I_0 \left[\frac{\rho^2}{4\sigma_1^2}\left(\frac{1}{r}-1\right)\right]
\end{align*}

\begin{align*}
    r = 1 \ , \ \ \ \ \ \ \ \ \sigma_1^2 = \sigma_2^2 = \sigma^2
\end{align*}

\begin{align*}
    P(\rho^2) &= \frac{1}{2\sigma^2} \exp{\left[-\frac{\rho^2}{4\sigma^2}\left(1+1\right)\right]}\ I_0 \left[\frac{\rho^2}{4\sigma^2}\left(1-1\right)\right]
    \\
    &= \frac{1}{2\sigma^2} \exp{\left[-\frac{\rho^2}{2\sigma^2}\right]}
\end{align*}
Which is a scaled \(\chi^2\) distribution with 2 degrees of freedom. By setting \(\sigma^2 = 1\) we see it reduces to a standard \(\chi^2\) distribution with 2 degrees of freedom. This is exactly what one would expect, as we have enforced that our 2-D Gaussian be cylindrically symmetric.

\bibliography{kl_expansion}{}
\bibliographystyle{aasjournalv7}



\end{document}